%% file: PEC_Management_004.tex
\documentclass[12pt]{article}
\usepackage{pdfpages}
\usepackage[flushleft]{threeparttable}
\usepackage{pdflscape}
\usepackage{amssymb}
\usepackage{dcolumn}
\usepackage{longtable}
\usepackage{booktabs}
\usepackage{setspace}
\usepackage{caption}
\usepackage{subcaption}
\usepackage{footnote}
\usepackage{fullpage}
\usepackage{mathrsfs,amsfonts}
\usepackage{amsmath}
\usepackage{graphicx}
\usepackage{float}
\usepackage{tabularx}
\usepackage[plainpages=false,pdfpagelabels]{hyperref}
\usepackage[english]{babel}
\usepackage[latin1]{inputenc}
\usepackage{nameref}
\usepackage [autostyle, english = american]{csquotes}
\usepackage{apacite}
\usepackage{rotating}
\usepackage[
margin=1in,
includefoot,
footskip=30pt,
]{geometry}
\usepackage[sc]{mathpazo}
\usepackage{tikz}
\usetikzlibrary{positioning}
\tikzset{mynode/.style={draw,align=center}}
\makeatletter\let\expandableinput\@@input\makeatother
\MakeOuterQuote{"}
\def\sym#1{\ifmmode^{#1}\else\(^{#1}\)\fi}

\newcolumntype{H}{>{\setbox0=\hbox\bgroup}c<{\egroup}@{}}

\date{} 	%

\usepackage{etoolbox}
\AtBeginEnvironment{table}{\singlespacing}
\AtBeginEnvironment{threeparttable}{\singlespacing}

\newcommand*\samethanks[1][\value{footnote}]{\footnotemark[#1]}
\usepackage{colortbl}
\usepackage{url}
\definecolor{darkblue}{rgb}{0,0,.4}
\definecolor{Maroon}{rgb}{0.5, 0.0, 0.0}
\hypersetup{colorlinks=true, breaklinks=true, citecolor=Maroon, linkcolor=darkblue, menucolor=darkblue, urlcolor=darkblue}

\title{Direct vs Indirect Management Training in Schools: Experimental Evidence from Mexico\thanks{Corresponding author: Mauricio Romero (\href{mailto:mtromero@itam.mx}{mtromero@itam.mx}). This study was possible thanks to the support of the Secterar\'ia de Educaci\'on P\'ublica (SEP) of Mexico. We are especially indebted to Pedro Velasco, Griselda Olmos, Lorenzo Baladr\'on, Germ\'an Cervantes, Javier Trevi\~no, and all the staff at SEP's Directorate of Education Management. We are especially grateful to Raissa Ebner, Renata Lemos, and Daniela Scur for their collaboration in this project's early stages and subsequent discussions. The design and analysis benefited from comments and suggestions from Mitch Downey, Enrique Seira, and Renata Lemos. Some of the results in this paper first appeared in the working paper ``School Management, Grants, and Test Scores: Experimental Evidence from Mexico'' (\url{http://hdl.handle.net/10986/35108}) and a draft of this paper was previously circulated under the title ``The Effect of Improving School Management on Test Scores: Experimental Evidence from Mexico''. Karina G\'omez provided excellent research assistance. The views expressed here are those of the authors alone and do not necessarily reflect the World Bank's opinions. Romero gratefully acknowledges financial support from the Asociaci\'on Mexicana de Cultura, A.C. All errors are our own.}}
\author{Mauricio Romero\thanks{ITAM}
\and
Juan Bedoya\thanks{Universidad de Cantabria}
\and
Monica Yanez-Pagans\thanks{The World Bank}
\and
Marcela Silveyra\samethanks[4]
\and
Rafael de Hoyos\samethanks[2] \samethanks[4]  \thanks{Xaber}
}
\date{October 12, 2021}
\usepackage{eso-pic}
\begin{document}
\AddToShipoutPictureFG*{\AtPageUpperLeft{\raisebox{-0.45in}[0pt][0pt]{\hspace*{0.75in}\parbox[t]{7in}{\normalfont\def\baselinestretch{1}\fontsize{6.5}{7.6}\selectfont This is the author accepted manuscript of the article Mauricio Romero, Juan Bedoya, Monica Yanez-Pagans, Marcela Silveyra and Rafael de Hoyos (2022), ``Direct vs indirect management training: Experimental evidence from schools in Mexico,'' Journal of Development Economics, 154, 102779. \copyright{} 2022. This manuscript version is made available under the CC BY-NC-ND 4.0 license https://creativecommons.org/licenses/by-nc-nd/4.0/. The version of record is available at: https://doi.org/10.1016/j.jdeveco.2021.102779}}}}

\begin{titlepage}
\newgeometry{left=0.6in,right=0.6in,top=0.2in,bottom=0.6in,headsep=0in,textwidth=7.1in}
\singlespacing
\maketitle
\thispagestyle{empty}
\begin{abstract}
We use a large-scale randomized experiment (across \input{tables/N_TotalEscuelas.tex}public primary schools in Mexico) to study the impact of providing schools directly with high-quality managerial training by professional trainers vis-\`a-vis through a cascade-style ``train the trainer'' model. The training focused on improving principals' capacities to collect and use data to monitor students' basic numeracy and literacy skills and to provide feedback to teachers on their instruction and pedagogical practices. After two years, the direct training improved schools' managerial capacity by 0\input{tables/index_sted3_coef_PEC_PLUS_vs_PEC.tex}\unskip$\sigma$ (p-value \input{tables/index_sted3_pvalue_PEC_PLUS_vs_PEC.tex}\unskip) (relative to ``train the trainer'' schools), but had no meaningful impact on student test scores (we can rule out an effect greater than \input{tables/prom_pca_std_RuleOut_PEC_PLUS_vs_PEC_robust.tex}\unskip$\sigma$ at the 95\% level).
\bigskip
\end{abstract}
\end{titlepage}
\newpage
\newgeometry{left=1in,right=1in,top=1in,bottom=1in,headsep=0in,textwidth=6.5in}
\onehalfspacing
\section{Introduction}
Schools are complex organizations that are often poorly managed. Across developed and developing countries, they tend to have worse management practices than hospitals and manufacturing firms \cite{bloom2014jeea, Bloom2015}. This is not surprising; school principals are chosen according to seniority in many countries. As a result, although they have years of classroom experience, principals may lack management skills.

We study the implementation of the Government of Mexico's large-scale \textit{Escuela al Centro} (in English, school at the center) strategy, designed to strengthen school autonomy and improve principals' managerial capacity. This strategy was implemented nationwide for three consecutive school years (2015--16, 2016--17, and 2017--18). A core component was managerial training for principals that focused on collecting and using data to monitor students' basic numeracy and literacy skills and providing feedback to teachers on their instruction and pedagogical practices. We randomly assigned \input{tables/N_TotalEscuelas.tex}eligible public primary schools  to one of two groups: (1) a ``train the trainer'' group, which received managerial training under a cascade model in which 10\% of school supervisors were trained by professional trainers, who then trained other supervisors, who in turn provided training to principals ($n=\input{tables/N_TotalEscuelas_Control.tex}$) and (2) a ``direct training'' group, in which principals received managerial training directly from a team of professional trainers ($n=\input{tables/N_TotalEscuelas_Treatment.tex}$).\footnote{Supervisors are the direct link between schools and educational authorities in each state. Supervisors are typically in charge of 8 to 20 schools \cite{paulo2012oecd}.}

We collected data on schools' managerial practices, using the Development World Management Survey (DWMS) \cite{lemos2016developing}, at baseline (in late 2015) and two years after the program was implemented (in early 2018). The DWMS measures different dimensions of schools' managerial practices, including operations management, people management, target setting, and monitoring. To measure students' learning, we use data from a nationwide standardized test (PLANEA).\footnote{\textit{Plan Nacional para la Evaluaci\'on de los Aprendizajes} (PLANEA) was designed by the Mexican Education Evaluation Institute, which measures Math and Spanish learning outcomes in grades 6, 9, and 12. PLANEA is aligned with the national curriculum and applied to a sample of students in all Mexican schools. In schools with fewer than 40 students in the grade assessed, every student is tested. In those with more than 40 students, a random sample is tested.}

Our results show a significant improvement of 0\input{tables/index_sted3_coef_PEC_PLUS_vs_PEC.tex}(p-value \input{tables/index_sted3_pvalue_PEC_PLUS_vs_PEC.tex}\unskip) standard deviations ($\sigma$ thereafter) in managerial capacities among ``direct training'' schools compared to ``train the trainer'' schools. The improvements in managerial capacities do not translate into meaningful impacts on student learning. Students in ``direct training'' schools have test scores that are \input{tables/prom_pca_coef_PEC_PLUS_vs_PEC}\unskip$\sigma$  higher than their counterparts in ``train the trainer'' schools. However, this difference is not statistically significant (p-value \input{tables/prom_pca_pvalue_PEC_PLUS_vs_PEC}\unskip) and we can rule out an effect greater than \input{tables/prom_pca_std_RuleOut_PEC_PLUS_vs_PEC_robust.tex}\unskip$\sigma$ on test scores at the 95\% level. There is little evidence of heterogeneity in treatment effects by baseline school characteristics.

The failure of ``direct training'' to significantly improve learning outcomes could be related to the weak contemporary correlation between managerial practices and test scores in Mexico (as measured by the DWMS). Our baseline data shows that a 1$\sigma$ improvement in managerial practices is associated with an increase of less than 0.1$\sigma$ in test scores, a weaker correlation than \citeA{Bloom2015} reported for several countries. However, even assuming a stronger link between management and test scores (an increase of 0.4$\sigma$ in test scores as the management index increases by one standard deviation)  based on the results from \citeA{Bloom2015} would imply that an increase of 0\input{tables/index_sted3_coef_PEC_PLUS_vs_PEC.tex}\unskip$\sigma$ in management practices should yield an increase in test scores of 0\input{tables/index_sted3_coef_PEC_PLUS_vs_PEC_bloom.tex}\unskip$\sigma$---the actual treatment effect was \input{tables/prom_pca_coef_PEC_PLUS_vs_PEC.tex}\unskip$\sigma$.\footnote{Alternately, using our own data---and under some strong assumptions that allow us to use the treatment as an instrument for DWMS scores---our treatment effect on DWMS implies an expected increase of \input{tables/prom_pca_coef_IV_Causal.tex}\unskip$\sigma$ in test scores, given the treatment effect on DWMS scores.} Overall, the expected treatment effects on learning outcomes (assuming previous correlational evidence is causal and given the treatment effects on management practices) are of the same order of magnitude as the actual treatment effects. While the intervention improved management practices, these improvements did not generate statistically significant (even with a sample size of \input{tables/N_TotalEscuelas.tex}schools) changes in learning outcomes. The fact we do not find treatment effects on test scores is not due to a lack of power. Our ex-post minimum detectable effect (MDE) is 0.081$\sigma$ for test scores (with power of 80\% and size of 5\%) \cite{Ioannidis2017,mckenzie2019ex}. Rather, this result likely implies the need for larger effects on management practices to find economically meaningful effects on test scores.\footnote{Alternatively, it could be the case that schools in Mexico are so well managed that the returns to additional increases in management are relatively low. However, comparing the distribution of DWMS scores in our setting to those in other countries found by \citeA{Bloom2015} suggests this is not the case.}

One way to boost the intervention's impact on management practices would be to increase principals' attendance to the training workshops. While ``direct training'' principals were about ten percentage points more likely to complete courses or receive counseling on how to carry out school director duties in the past, less than 25\% completed the entire training ($\sim$ 80 hours), and roughly 10\% completed less than 20 hours of the training. Instrumental variable approaches suggest boosting attendance to the training workshops would result in further improvements in management that would translate into meaningful impacts in student learning outcomes. However, we take these results as suggestive evidence that requires further confirmation in future studies due to measurement errors in the attendance data.

We contribute to the literature and policy debate on improving school management in low- and middle-income countries. Our study advances research that explores the relationship between school management and student outcomes \cite{WB2007summarypaper}. Recent evidence, mostly from developed countries, demonstrates that management practices are an important determinant of school effectiveness. Using data for 39 charter schools in the United States, \citeA{DobbieFryer2013} show that traditional school inputs such as class size and teaching certifications cannot explain differences in school effectiveness. However, school management practices, such as providing feedback to teachers and using data to guide instruction, are a significant determinant of school effectiveness \cite{Fryer2014injecting}. In line with \citeA{Fryer2014injecting}'s findings, \citeA{Bloom2015}  document a positive and statistically significant correlation between managerial practices and student learning outcomes. There is also evidence from India that learning outcomes and progress are positively correlated with managerial practices \cite{NBERw28336}.  Our baseline data adds to the evidence base on the correlation between school management and learning outcomes. We find a weaker correlation between them than previous studies have identified, which could be partially explained by the low autonomy in the Mexican public education system --- \citeA{Bloom2015} shows higher school autonomy is correlated with higher management scores. \footnote{Mexican schools are less autonomous than schools in other Organization for Economic Co-operation and Development (OECD) countries \cite{hopkins2007reflections,OECD2016}.}

Moreover, we provide experimental estimates of the relative effectiveness of two strategies to improve school principals' managerial capacity on management practices and student learning outcomes in a developing country. While there is evidence from the US that training programs to improve school principals' managerial practices have a positive effect on student learning outcomes \cite{Fryer2017}, our evidence and findings from other developing countries suggest otherwise.  A closely related paper by \citeA{NBERw28129} shows that an attempt to improve management quality in Indian schools by inducing principals to adopt  ``best practices'' had no impact on student outcomes.  India's accountability and incentive structure for principals is rather weak (as it is in Mexico), which the authors argue may explain why improving managerial practices has little or no effect on test scores.\footnote{A second potential explanation for the lack of impact is that managerial practices take longer to improve student education outcomes (see \citeA{de2020great}).}

\section{Context and intervention}\label{sec:context_intervention}
\subsection{Context} \label{sec:context}

Mexico's primary education system (grades 1 to 6) has more than 14 million students and 573,000 teachers distributed across roughly 100,000 schools.\footnote{Unlike other countries in Latin America, Mexico has a small private education sector that accounts for only 10\% of the total primary enrollment \cite{Elacqua2018}.} The system is highly decentralized: 32 state-level education systems follow a common national curriculum and general guidelines from the Federal Secretariat of Public Education (Federal SEP, from its acronym in Spanish). However, local governments are fully responsible for administering each state-level Secretariat of Public Education. 

Access to primary education in Mexico is high, with over 98\% of children aged 6 to 12 enrolled in the education system \cite{WorldBank2017a,DGP2018}. However, the quality of education is low. Although almost all children graduate from primary school \cite{WorldBank2017}, fewer than half of them achieve basic proficiency in math and Spanish (and only one in three in marginalized areas) according to 2018  nationwide standardized tests \cite{INEE2018}.

Mexico has three types of public primary schools: general primary schools (which teach most children), and indigenous and community schools, which serve roughly 800,000 and 400,000 students, respectively. These include many small, multi-grade schools with small numbers of students.\footnote{The smallest 40\% of primary schools in the country serve 8.5\% of its primary school students. By comparison, Mexico has less than half of the student population of the United States, but 50\% more schools.} The existence of a large number of small schools increases the governance challenges and requires tailored management models.

These governance challenges are compounded by a high rotation of teachers and school principals and---until recently---the lack of a system to regulate the entry and promotion of teachers. Previously, the national teachers' union influenced teachers' (and school principals') appointments \cite{alvarez2007institutional}. In 2013, the central government implemented a major education reform that defined and regulated a merit-based process to hire and promote teachers and principals. It also introduced the \textit{Escuela al Centro} strategy to enhance principals' managerial capacities to improve students' learning outcomes.

\subsection{The \textit{Escuela al Centro} strategy}
The government implemented the \textit{Escuela al Centro} strategy nationwide for three consecutive school years (2015--16, 2016--17, and 2017--18). It had two main components--the provision of school grants and school principals' managerial training.\footnote{The description of the \textit{Escuela al Centro} strategy is available at: \url{http://www.dof.gob.mx/nota_detalle_popup.php?codigo=5488338}, and the operating rules are available at: \url{http://www.dof.gob.mx/nota_detalle.php?codigo=5509544&fecha=29/12/2017}.}

The grant component consisted of an annual monetary transfer to schools that submitted an improvement plan approved by their school council. The grants ranged from USD 1,500--15,000 depending on the school's size (about USD 5--50 per student). Schools used these grants to implement their annual improvement plans and pay for basic supplies and repairs. As explained in Section \ref{sec:randomization}, all schools in our sample received these grants.

The training component focused on improving school principals' capacity to collect and use data to monitor students' basic numeracy and literacy skills and provide teachers with feedback on their teaching styles. To implement this training, the Federal SEP developed two tools: (i) a student assessment to monitor foundational skills (\textit{Sistema de Alerta Temprana en Escuelas de Educaci\'on B\'asica}, SisAT) and (ii) a Stallings classroom observation tool to provide feedback to teachers on how to improve their instructional and pedagogical practices.

The SisAT was developed based on evidence that providing school principals in Mexico with information on what areas of the national curriculum are the most challenging for students, based on national standardized learning assessments, had positive effects on student learning \cite{deHoyos2017,deHoyos2019}. It includes items from past national standardized assessments to measure students' basic numeracy and literacy skills and identify lagging students to trigger early remedial actions. Teachers administer the SisAT and input the scores into a simple software program that generates a detailed report and flags students with significant learning gaps. The SisAT also pinpoints the most challenging areas of the national curriculum for students and classrooms.  While schools were free to decide when to administer the SisAT, most did so at the beginning of the school year to generate baseline measures to include in their school improvement plans and throughout the school year to monitor students' progress.

The Stallings classroom observation tool was developed based on evidence that using school principals to coach teachers improves student learning in Mexico \cite{SecretariadeEducacionPublica2015}. It collects information on the teacher's use of time in the classroom, including the activities conducted, pedagogical practices, use of educational materials, and level of student engagement \cite{Stallings1977,Stallings1988}. The tool helps school principals systematically collect data to provide feedback to teachers on how to improve their teaching.

The Federal SEP developed a high-quality training strategy, including learning materials, to help principals use the SisAT and the Stallings classroom observation tool. The training consisted of 40 hours of instruction per tool.\footnote{These training materials are available at the \textit{Escuela al Centro} website: \url{https://escuelaalcentro.com/intervenciones/descarga-los-materiales/}.} The SEP used a ``train the trainer'' cascade model to roll out the \textit{Escuela al Centro} strategy throughout the country. State-level education authorities selected 10\% of all primary school supervisors to receive the training from a professional team that included staff involved in designing the tools. The trained supervisors then provided training to the other supervisors in their state. After all supervisors in a state were trained (by either the professionals or their peers), they then proceeded to train the school principals in their jurisdictions. To test the efficacy of the cascade model versus professional training, the SEP provided professional training to some school principals.

\section{Research design and data}\label{sec:researchdesignsampling}

\subsection{Sampling and randomization}\label{sec:randomization}

To test the effectiveness of the professional training, the SEP invited all 32 states in the country to participate in an impact evaluation. The seven states that met the requirements---Durango, Estado de M\'exico, Morelos, Tlaxcala, Guanajuato, Tabasco, and Puebla---were selected to be part of this research study (see Figure \ref{fig:mapa}).\footnote{From the 32 states in Mexico, 14 states expressed interest in participating in the impact evaluation. However, only seven complied with the required paperwork.}

The local education authorities invited all public primary schools in all seven states to apply for the school grant component of \textit{Escuela al Centro}. We randomly assigned the \input{tables/N_TotalEscuelas.tex}schools that applied to the grants to one of two groups: (1)  ``train the trainer'' schools, which received a school grant and school principals' managerial training using the cascade model ($n=\input{tables/N_TotalEscuelas_Control.tex}$) or  (2) ``direct training'' schools, which received a school grant and professional training ($n=\input{tables/N_TotalEscuelas_Treatment.tex}$).\footnote{Some principals in ``direct training'' schools also benefited from short-term leadership certificate training programs offered by state-level education authorities. These programs focused on leadership issues, in line with the national school principal's profile standards. As explained in more detail in Section \ref{sec:data}, the DWMS---the instrument we use to measure principals' overall managerial practices---does not take leadership practices into account. Appendix \ref{sec:diplomado} provides further details on the states' short-term certification programs.}

Our experimental design allows us to estimate the causal effects of using professional trainers vs. the cascade model to train school principals.\footnote{While it is not possible to experimentally identify the impact of the cascade-style training vis-\`a-vis no training at all, there is evidence that cascade training models tend to be relatively ineffective \cite{popova2018teacher}.}

Our sample included public primary schools that chose to participate in the program. To be eligible, schools had to have more than 60 students; those with at least one classroom with students from different grades were excluded.\footnote{Small schools were excluded because the managerial intervention was focused on training principals to coach teachers. In small schools, principals also teach and thus need different management models.} Therefore, the schools included in the experiment have more students and teachers and are more likely to be urban than the average public primary school in Mexico (see Table \ref{tab:balance_external}).

The randomization protocol varied slightly across the seven participating states. Broadly, schools were first stratified into different groups (by enrollment and location) and then randomly assigned to either the treatment (``direct training'' by professional trainers) or control (cascade-style training) group. Section \ref{sec:experimental_details} details each state's sampling and randomization strategy.

\subsection{Data}\label{sec:data}
We collected primary data on the principals' managerial practices and perceptions of the quality of the training they received. We also use secondary data from administrative records provided by SEP that include: (i) student learning outcomes; (ii) school marginalization index; and (iii) information on schools' infrastructure, enrollment rates, and number of teachers. Our study period coincides with two school years, 2015--16 (baseline) and 2017--18 (follow-up). In addition, the baseline and follow-up months roughly coincide with the nationwide standardized test application dates, which allow us to measure the intervention's impact on both management practices and student test scores.

\subsubsection{Primary data}
Information on schools' managerial practices was collected using the DWMS---an adaptation of the World Management Survey (WMS), originally developed to measure the quality of management practices in manufacturing firms in developed \cite{bloom2007} and developing countries \cite{bloom2013does}.\footnote{For more on the DWMS survey instrument, see \citeA{lemos2016developing} and \url{https://developingmanagement.org/}} The WMS and the DWMS were subsequently adapted to measure management quality in the education and health sectors \cite{Bloom2015,wmshospitals}. The WMS and DWMS are fully comparable; the latter can better identify granular differences in management practices at the lower end of the management quality distribution, where most public schools and hospitals in developing countries are located.

The DWMS adaptation to measure management practices in schools in developing countries consists of a recorded interview with the school principal. The interview includes 23 open-ended questions that collect information on four dimensions: operations management, people management, target setting, and monitoring.\footnote{The DWMS adaptation for Mexico included an additional dimension, leadership. Having this additional dimension responded to the government's need to better align the DWMS instrument to the rules of operation of \textit{Escuela al Centro}. All the analyses reported in this paper exclude the leadership dimension when constructing the overall DMWS index to ensure it is comparable with other settings.} The interviews, conducted by a team of two trained enumerators (one coder and one interviewer), lasted around two hours. While the DWMS is designed to be less subjective than the WMS to overcome the lower capacity of enumerators in developing countries, there is still considerable room for enumerator subjectivity in data coding. We assigned the same team of trained enumerators to code the audio files from all the original interviews to ensure comparability over time. Unfortunately, 32\% of the audio files from the baseline, and 16\% from the follow-up, were damaged when we asked the enumerators to code the interviews. Schools with and without misplaced audio files in the endline are statistically indistinguishable in observable characteristics (see Tables \ref{tab:balance_reescuchas} and \ref{tab:Balance_reescucha_DID}). Thus, our results are unlikely to be driven by differences in observable or unobservable characteristics between schools with and without functioning audio files, including the treatment status. To ensure comparability across schools, we randomly assigned audio files to enumerators and control for enumerator fixed effects in all the regressions. We conducted the baseline DWMS surveys between October 2015 and May 2016, and the follow-up surveys from January to May 2018.\footnote{\url{https://escuelaalcentro.com/} has a detailed timeline of when different rounds of data collection took place in each state.}

For reference, we compare the distribution of management scores in our setting (at baseline) to the distribution in India, Brazil, and the US from \citeA{Bloom2015} --- see Figure \ref{fig:comparison}. Overall, the average school in our setting has a higher management score than the average school in India (2.1 vs 1.7), a similar score to the average school in Brazil (2.1 vs 2.0) and a lower score than the average school in the US (2.1 vs 2.7). However, the dispersion in management practices in our setting is lower, which could be explained by the restrictions imposed on the experimental sample (e.g., excluding small multi-grade public schools and all private schools).

School principals also completed two online surveys to assess the quality of managerial training---one for each tool. The surveys included questions about different elements of the tools and their associated training. Since the surveys were not mandatory, many school principals did not complete them. Schools that answered the online surveys are statistically different from those that did not in several observable characteristics, including the treatment status (see Tables \ref{tab:balance_stalling}--\ref{tab:balance_sisat_DID}). For completeness, we report some basic statistics from these two online surveys. However, their information is not representative of our experimental sample due to sample selection (i.e., it has differential attrition across treatments and within each treatment); therefore, we exclude this data from our main analysis.

\subsubsection{Secondary data}
We use three types of secondary data. First, we measure student learning outcomes using PLANEA test scores. The exam was administered to grade 6 in June 2015 and June 2018. SEP gave the authors access to anonymized student-level data for both years for all schools in our sample. As part of registering their school for PLANEA, principals need to fill a survey (PLANEA-Contexto). The survey asks about their daily activities and the challenges they face. We use these surveys as a secondary measure of principals' management practices and their exposure to the training.

Second, we gathered information on the location of each school from the PLANEA data. We used this information to match each school to its locality's marginalization index, which accounts for deficiencies in education, housing, population, and household income.\footnote{\textit{Consejo Nacional de Poblaci\'on} (CONAPO) estimates this index.} Third, we use administrative school census data collected by federal and state-level education authorities known as \textit{Formato 911}. Since 1998, \textit{Formato 911} has been collected at the beginning and end of each school year. It gathers basic information on the number of students, the number of teachers and their qualifications, the school principal's characteristics, the number of classrooms, and its geographic location. This school census data can be matched with the PLANEA data.\footnote{All the data used in this paper can be downloaded from \url{www.xaber.org.mx}.}

\subsection{Balance and attrition}\label{sec:balance}
Most student and school characteristics are balanced across treatment arms at baseline (see Table \ref{tab:balance}). The average school in our sample has \input{tables/f_T_estu_General_mean.tex}students, \input{tables/f_T_profe_General_mean.tex}teachers, and a pupil--teacher ratio of \input{tables/f_studteach_ratio_General_mean.tex}\unskip; \input{tables/Urbanas_General_mean.tex}\unskip\% of schools are in rural areas and \input{tables/Alta_marginacion_General_mean.tex}\unskip\% are in areas categorized as poor or very poor by the government. The last two rows of the table show the fraction of schools for which we have endline DWMS  and PLANEA data (in 2018). We have PLANEA data for nearly all schools ($\sim$99\%) and DWMS data for $\sim$77\% of schools (due to damaged audio files from the interviews, as mentioned above). The proportion of schools with both PLANEA and DWMS data is balanced across treatments.

\begin{center}
\begin{table}[H]
\centering
\caption {Balance across treatment groups}\label{tab:balance}
\centering
\begin{threeparttable}
\setlength\tabcolsep{3pt}
\begin{tabular}{lccc}
                   	\toprule
                   	& (1)    	& (2)    	& (3)                      	\\
                   	& \multicolumn{2}{c}{\textbf{Mean (SD)}}                          	& \multicolumn{1}{c}{\textbf{Difference}} \\
                   	\cmidrule(lr){2-3}\cmidrule(lr){4-4}   & Train the trainer & Direct training &  (2)-(1)     	 \\
                   	\midrule
                   	\expandableinput tables/EstrBalance_General.tex
                   	\midrule
                   	Observations & \input{tables/N_f_T_estu_General_Control}  & \input{tables/N_f_T_estu_General_PecPlus} & \input{tables/N_f_T_estu_General_Dif2} \\
\bottomrule
\end{tabular}
\begin{tablenotes}
\footnotesize
\item This table presents the means and standard deviations (in parentheses) for ``train the trainer'' (Column 1) and ``direct training'' schools (Column 2). The differences reported in Column 3 take into account the randomization design (i.e., including strata fixed effects), and standard errors (in parentheses) are clustered at the school level. Achievement level (L) refers to the PLANEA 2015 exam results, which are scored from L-I (lowest) to L-IV (highest). \textit{Marginalization} is a variable coded 1 for areas with ``high'' or ``very high'' marginalization, and 0 otherwise according to CONAPO. \textit{Urbanization} is a variable coded 1 for schools located in an urban area, and 0 otherwise. The number of students and teachers is taken from \textit{Formato 911} for the 2015--2016 academic year.   \sym{*} \(p<0.10\), \sym{**} \(p<0.05\), \sym{***} \(p<0.01\)
\end{tablenotes}
\end{threeparttable}
\end{table}
\end{center}
\subsection{Compliance}\label{sec:compliance}
To measure compliance with the evaluation's original design, we compiled information on whether school principals reported attending the training sessions on the two tools. As mentioned above, since the characteristics of schools that answered the survey are different from those that did not (see Tables \ref{tab:balance_stalling}--\ref{tab:balance_sisat_DID}), these results should be interpreted with caution. Due to the sample selection in the compliance measures and the inability to directly compare the training hours across treatment arms (cascade vs. direct), local average treatment effect estimates using the treatment assignment as an instrument for the number of training hours principals report are difficult to interpret and likely biased.

While virtually no principals in ``train the trainer'' schools completed the full training on the use of either tool, less than half ($\sim$40\%) received some training (10--39 hours) through the cascade model (see Columns 1 and 2 of Table \ref{tab:compliance}). About one-quarter of principals in ``direct training'' schools (20--25\%) completed the training on both tools, and roughly 80\% received some training from professionals. The difference between treatment groups is statistically significant for both completed training and the indicator for some training. This is further supported by evidence from surveys principals completed as part of the nationwide student standardized test (PLANEA-Contexto surveys) in 2018. Specifically, ``direct training'' principals were more likely to complete courses or receive counseling on how to carry out school director duties in the past 12 months (see Panel A, Table \ref{tab:contexto}).

\begin{center}
\begin{table}[H]
\centering
\caption {Compliance across treatment groups}\label{tab:compliance}
\centering
\begin{threeparttable}
\setlength\tabcolsep{3pt}
\begin{tabular}{lccc}
                   	\toprule
                   	& (1)    	& (2)    	& (3)                      	\\
                   	& \multicolumn{2}{c}{\textbf{Mean (SD)}}                          	& \multicolumn{1}{c}{\textbf{Difference}} \\
                   	\cmidrule(lr){2-3}\cmidrule(lr){4-4}   & Train the trainer & Direct training &  (2)-(1)     	 \\
                   	\midrule
\multicolumn{4}{l}{\textbf{Panel A: Stallings classroom observation tool}}\\                      	
                   	\input{tables/ComplianceStallings.tex}
                   	Observations & \input{tables/N_obs_participo_40_Control} &  \input{tables/N_obs_participo_40_PecPlus} & \input{tables/N_obs_participo_40_Dif2} \\
\midrule
\multicolumn{4}{l}{\textbf{Panel B: Foundational skills measurement tool (SisAT) }}\\                  	
                   	
                   	\input{tables/ComplianceSISAT.tex}
                   	Observations & \input{tables/N_sis_participo_40_Control} &  \input{tables/N_sis_participo_40_PecPlus} &  \input{tables/N_sis_participo_40_Dif2}\\           	
\bottomrule
       	\end{tabular}
\begin{tablenotes}
\footnotesize
\item This table presents the means and standard deviations (in parentheses) for ``train the trainer'' (Column 1) and ``direct training'' schools (Column 2). The differences reported in Column 3 take into account the randomization design (i.e., including strata fixed effects), and standard errors (in parentheses) are clustered at the school level. Panel A has information on whether the school principal attended the training sessions for the Stallings classroom observation tool (and how many hours). Panel B has information on whether the school principal attended the training sessions on SisAT (and how many hours).  \sym{*} \(p<0.10\), \sym{**} \(p<0.05\), \sym{***} \(p<0.01\)
\end{tablenotes}
\end{threeparttable}
\end{table}
\end{center}

\section{Results}\label{sec:results}
\subsection{Correlation between management (DWMS) and learning}\label{sec:correlation_control}
We first explore the correlation between learning outcomes and DWMS at baseline. We seek to replicate the analysis in \citeA{Bloom2015} and compare our results with those previously found in the literature on the magnitude of the relationship between student learning outcomes and school management measured by the DWMS.

In our data, better management quality, as measured by the DWMS, is only marginally correlated with better educational outcomes (see Table \ref{tab:DWMS_2015}). A one-standard-deviation increase in the DWMS index is associated with an increase of \input{tables/DWMS_2015_1.tex}\unskip$\sigma$--\input{tables/DWMS_2015_3.tex}\unskip$\sigma$ in student test scores. We follow \citeA{Bloom2015} and control for the number of pupils in the school, the pupil-teacher ratio, and the marginalization index (Column 4). We also control for measurement error by adding interviewer fixed effects (Column 5). The point estimate is robust to various controls and is never statistically significant. By comparison, \citeA{Bloom2015} find that a one-standard-deviation increase in the WMS index is associated with an increase in pupil outcomes of 0.2--0.4$\sigma$. In Brazil, the setting included in their study closest to Mexico, a one-standard-deviation increase in the WMS index is associated with an increase in pupil outcomes of 0.104$\sigma$. Thus overall, we find a lower correlation between outcomes and management than previously documented in other countries.

Of the four components of the DWMS (operations, monitoring, targets, and people), targets was the most closely correlated with student outcomes, followed by monitoring and people; none of them demonstrated a statistically significant correlation with test scores in our setting (see Table \ref{tab:DWMS_Detailed_2015}).

\begin{center}
\begin{table}[H]
\centering
\caption{Association between DWMS and test scores at baseline (all schools in the sample)}\label{tab:DWMS_2015}
\centering
\begin{threeparttable}
\begin{tabular}{lccccc}
                   	\toprule
                   	& (1)    	& (2)    	& (3)                     	& (4) 	& (5)   	\\
                   	& \multicolumn{5}{c}{\textbf{PLANEA 2015 scores}}   \\
                   	\midrule
                   	\expandableinput tables/DWMS_2015.tex
                   	\midrule
State FE & No & Yes & Yes & Yes & Yes \\
Strata FE & No & No & Yes & Yes & Yes \\
Controls & No & No & No & Yes & Yes \\
Enumerator FE & No & No & No & No & Yes \\
\bottomrule
       	\end{tabular}
\begin{tablenotes}
\footnotesize
\item This table presents the conditional correlation between the DWMS and student test scores at baseline across all schools in our sample. State FE indicates whether state fixed effects are included. Strata FE indicates whether strata fixed effects are included. Controls indicates whether the regression controls for the number of pupils in the school, the pupil--teacher ratio, and the marginalization index. Enumerator FE indicates whether interviewer dummies are included.  Standard errors are clustered at the school level. \sym{*} \(p<0.10\), \sym{**} \(p<0.05\), \sym{***} \(p<0.01\)
\end{tablenotes}
\end{threeparttable}
\end{table}
\end{center}

\subsection{Experimental results}
Our main estimating equation for student-level outcomes is:
\begin{eqnarray}
Y_{isg} &=& \alpha_g + \gamma_{1} DirectTraining_{s} + \varepsilon_{isg}  \label{e:a3}
\end{eqnarray}

where $Y_{isg}$ is the outcome of interest of student $i$ in school $s$ in group $g$ (denoting the stratification group used to assign treatment), $\alpha_g$ are strata fixed effects, $DirectTraining_{s}$ indicates whether school $s$ received training directly provided by professional trainers, and $\varepsilon_{isg}$ is an error term.  We use a similar specification without $i$ subscript to examine school-level outcomes. We estimate these models using ordinary least squares, clustering standard errors at the school level. $\gamma_{1}$ is the coefficient of interest and reflects the difference between the two types of training. 

\begin{center}
\begin{table}[H]
\centering
\caption{Effects on the DWMS and on learning outcomes}\label{tab:management_learning}
\centering
\begin{threeparttable}
\begin{tabular}{lcccccc}
                   	\toprule
\multicolumn{4}{l}{\textbf{Panel A: DWMS and its components}}\\
                   	& (1) & (2) & (3) & (4) & (5) & (6)  \\
                   	& DWMS  & Operations & Monitoring & Targets & People & Leadership \\
                   	\midrule
                   	Direct training
\input{tables/General_PEC_PLUSESTRA.tex}
\addlinespace
\addlinespace
                   	\toprule
\multicolumn{4}{l}{\textbf{Panel B: Learning outcomes}}\\
                   	& (1) 	& (2)  	& (3) 	& (4) 	\\
                   	& Math	& Language & Average & PCA 	\\
                   	\midrule
                   	Direct training
\input{tables/Resultados_PEC_PLUSVSPECESTR.tex}
                   	\bottomrule
                   	\end{tabular}
                   	\begin{tablenotes}
\footnotesize
\item Panel A presents the treatment effects on management practices (measured using the DWMS). The outcome in Column 1 is the composite index of management practices, while Columns 2--5 display the outcomes for individual components of the management index. Finally, Column 6 has the additional dimension, leadership; the SEP asked for this dimension to be measure in addition to the four traditional components of the DWMS.  The overall DMWS index used in Column 1 excludes the leadership dimension to ensure comprability with other settings. Panel B presents the treatment effects on learning outcomes (measured using PLANEA scores). The outcomes are math test scores (Column 1), language test scores (Column 2), the average across subjects (Column 3), and a composite index across subjects (Column 4). All regressions account for the randomization design (i.e., they include strata fixed effects). Panel A regressions also include enumerator fixed effects. Standard errors are clustered at the school level. \sym{*} \(p<0.10\), \sym{**} \(p<0.05\), \sym{***} \(p<0.01\)
\end{tablenotes}
\end{threeparttable}
\end{table}
\end{center}

Overall, the direct training intervention improved management practices relative to the indirect training (see Panel A, Table \ref{tab:management_learning}). Management scores in schools that received direct training were 0\input{tables/index_sted3_coef_PEC_PLUS_vs_PEC.tex}\unskip$\sigma$ (p-value \input{tables/index_sted3_pvalue_PEC_PLUS_vs_PEC.tex}\unskip) higher than in ``train the trainer'' schools. Therefore, our results show that it pays off to invest in professional trainers to improve school principals' management capacities.\footnote{According to surveys administered to principals as part of the nationwide student standardized test (PLANEA-Contexto surveys), in 2018 ``direct training'' principals were not more likely than those trained using the cascade method to undertake activities to improve learning outcomes, observe classroom teaching, help teachers improve their pedagogical practices, or provide parents with school and student performance information (see Panel B, Table \ref{tab:contexto}). However, these self-reported measures are likely inflated by social desirability bias given the (likely unrealistic) high proportion of principals who report doing these activities often or very often. Thus, we do not believe the difference between the ``train the trainer'' and ``direct training'' from these self-reported measures accurately reflects treatment effects.}

Given the nature of the intervention (direct vs. indirect training on the Stallings and the SisAT tools) is not surprising that the ``Operations'' and ``Monitoring'' dimensions improve the most. ``Operations'' partially measures whether there is data-driven planning, as well as personalization of instruction and learning ---  goals the Stallings and the SisAT specifically help with. Likewise, ``Monitoring'' partially measures whether school performance is measured frequently and appropriately ( SisAT does this for students, and Stallings does it for teachers). Given the limitations principals face to dismiss or promote teachers, it is not surprising that the treatment effect on ``People/talent management'' is lower. However, measuring teachers' performance (via Stallings) enables principals to provide soft incentives (e.g., better teaching assignments or non-pecuniary rewards).\footnote{We further explore whether it is reasonable to expect that providing training on two tools would improve managerial practices in Section \ref{sec:implementation}. We address this question by looking at the correlation between the self-reported information on the use of the Stallings classroom observation and SisAT tools on both DWMS. We find that ``direct training'' schools are more likely to use the management tools provided to them, and the use of these tools is correlated with the DWMS. However, since schools that answered these surveys are statistically different from those that did not in several observable characteristics, including treatment status (see Tables \ref{tab:balance_stalling}--\ref{tab:balance_sisat_DID}), these correlations may be biased and are presented for completeness.}

While management practices improved as a result of the direct training intervention, test scores did not (see Panel B, Table \ref{tab:management_learning}). Students in ``direct training'' schools scored \input{tables/prom_pca_coef_PEC_PLUS_vs_PEC.tex}\unskip$\sigma$ (p-value \input{tables/prom_pca_pvalue_PEC_PLUS_vs_PEC.tex}\unskip) higher than those in ``train the trainer'' schools. We can rule out, at the 95\% confidence level, the possibility that test scores increased by more than \input{tables/prom_pca_RuleOut_PEC_PLUS_vs_PEC.tex}\unskip$\sigma$ with respect to ``train the trainer'' schools. This result is robust to a series of student- and school-level controls (see Table \ref{tab:learning_robust}). Including controls allows us to rule out an effect greater than \input{tables/prom_pca_std_RuleOut_PEC_PLUS_vs_PEC_robust.tex}\unskip$\sigma$ at the 95\% level. Finally, there is no evidence that the ``direct training'' affected other outcomes such as grade repetition or enrollment rates (see Table \ref{tab:other}).

\subsection{Discussion: The lack of effect of direct training on test scores}

As mentioned above, \citeA{Bloom2015} find that a one-standard-deviation increase in the WMS index is associated with an increase in pupil outcomes of 0.2$\sigma$--0.4$\sigma$. The evidence from our baseline shows a weaker correlation between management practices and test scores. Thus, optimistically assuming that a one-standard-deviation increase in management practices generates a treatment effect of 0.4$\sigma$ on student learning, an increase of 0\input{tables/index_sted3_coef_PEC_PLUS_vs_PEC.tex}\unskip$\sigma$ in management practices  should yield an increase in test scores of 0\input{tables/index_sted3_coef_PEC_PLUS_vs_PEC_bloom.tex}\unskip$\sigma$---the actual treatment effect was \input{tables/prom_pca_coef_PEC_PLUS_vs_PEC.tex}\unskip$\sigma$.

We also estimate the effect of an increase in the DWMS index on test scores using the treatment assignment to instrument for the DWMS index. While this requires a strong assumption that the DWMS completely captures any possible effect of the treatment on test scores, it provides a different benchmark of the plausible causal effect of improvements in management practices on test scores. The instrumental variable approach suggests increasing the DWMS by one standard deviation increases test scores by \input{tables/prom_pca_coef_IV.tex}\unskip$\sigma$ (see Table \ref{tab:IV}). This implies an expected increase of \input{tables/prom_pca_coef_IV_Causal.tex}\unskip$\sigma$ in test scores, given the treatment effect on DWMS scores.

Further, the components of the DWMS index that \citeA{Bloom2015} find are more associated with test scores, are the ones where the direct training intervention improved management practices the least relative to the indirect training (see Columns 2-4 in Panel A of Table \ref{tab:management_learning}). Specifically, the treatment effect on the two components that have the highest association with learning outcomes (``people/latent management'' and ``target setting'') are the lowest.\footnote{\citeA{Bloom2015} find that of the four components of the DWMS, ``people/latent management'' had the highest association with test scores (an increase of one standard deviation in ``people/latent management'' score was associated with an increase of 0.257 standard deviation in pupil test scores), followed by ``target setting'' (associated with an increase of 0.158 standard deviation in pupil test scores), ``monitoring''  (associated with an increase of 0.133 standard deviation in pupil test scores) and ``operations''  (associated with an increase of 0.093 standard deviation in pupil test scores).}

Overall, the expected treatment effects on learning outcomes (given the treatment effects on management practices) are of the same order of magnitude as the actual treatment effects. While the direct training intervention improved management practices relative to the indirect training, these improvements did not generate statistically significant changes in learning outcomes (even with a sample size of \input{tables/N_TotalEscuelas.tex}schools). However, we cannot rule out the possibility that management had a \textit{small} positive impact on learning.

Given the low overall attendance rate to the training workshops (see Section \ref{sec:compliance}), we explore whether increasing participation in the training workshops would result in further improvements in management practices and larger learning gains. To answer this question we use an instrumental variable approach to study the effects of attending more training workshops. Specifically, we instrument attendance to training workshops with whether a school was randomly assigned to ``direct training''.

However, we face a trade-off between two different approaches to measure workshop attendance. We could use PLANEA-Contexto surveys, which all principals answered, but that do not ask about training workshops from our program specifically, but rather about any courses or counseling on how to carry out school director duties in the past. On the other hand, using the online surveys to measure (self-reported) attendance to the training workshops in this program will likely induce sample selection bias since the characteristics of schools that answered the survey are different from those that did not. We report both. While neither approach is perfect, both suggest similar results.

Using the PLANEA-Contexto surveys suggests that attending any courses or counseling on how to carry out school director duties increases both management practices and learning outcomes (see Panel B, Table \ref{tab:IV_Training}). The local average treatment effects (LATE) here represent the effects of attending any workshops, not just those related to our program, for the compilers who are more likely to attend a workshop due to the ``direct training'' treatment. While attending any courses or counseling on how to carry out school director duties is likely to capture a significant portion of the effect of ``direct training'', it is unlikely to be the only channel through which the treatment affects outcomes --- a necessary condition for the LATE to be valid.

Using the online surveys suggests that attending the training workshops from this program increases both management practices and learning outcomes (see Panel A, Table \ref{tab:IV_Training}). However, the local average treatment effects (LATE) are likely biased due to sample selection caused by the differential attrition in the survey. In addition, and as mentioned above, the training hours across the treatment arms (cascade vs. direct) are not directly comparable.

Overall, while both approaches have limitations, they suggest one way to boost the intervention's impact on management practices and learning outcomes would be to increase principals' attendance to the training workshops.

\begin{center}
\begin{table}[H]
\centering
\caption{Effects of principal's attendance to the training workshops}\label{tab:IV_Training}
\centering
\begin{threeparttable}
\begin{tabular}{lcccc}
                	\toprule
                   	& (1) & (2) & (3) & (4)   \\
                   	& DWMS  & DWMS & PLANEA  & PLANEA  \\
                   	\midrule
\multicolumn{4}{l}{\textbf{Panel A: Online surveys}}\\
\input{tables/IV_Valora_Management.tex}
\addlinespace
	\midrule
\multicolumn{4}{l}{\textbf{Panel B: PLANEA - Contexto}}\\
\input{tables/IV_ContextoSurvey.tex}
                   	\bottomrule
                   	\end{tabular}
                   	\begin{tablenotes}
\footnotesize
\item Panel A presents the effect of a principal attending at least 10 hours of training on the DWMS score (Columns 1) and the overall PLANEA score (Column 3), as well as the effect of a principal attending all training on the DWMS score (Columns 2) and the overall PLANEA score (Column 4). Attendance (in both cases) is instrumented with the treatment allocation. The F statistic of the first stage is presented in the bottom row (see Table \ref{tab:compliance} for details on the first stage). Columns 1--2 use data at the school level, while Columns 3--4 use data at the student level. Attendance is measured using online surveys which have differential attrition across treatments (see Tables \ref{tab:balance_stalling}--\ref{tab:balance_sisat_DID}). Panel B presents the effect of a principal ever attending a training workshop (on any topic related to his or her duties) on the DWMS score (Columns 1) and the overall PLANEA score (Column 3), as well as the effect of a principal attending a training workshop (on any topic related to his or her duties) in the past 12 months on the DWMS score (Columns 2) and the overall PLANEA score (Column 4). Attendance (in both cases) is instrumented with the treatment allocation. The F statistic of the first stage is presented in the bottom row (see Table \ref{tab:contexto} for details on the first stage). Columns 1--2 use data at the school level, while Columns 3--4 use data at the student level.  Attendance is measured using PLANEA-Contexto surveys which do not have differential attrition across treatments (see Table \ref{tab:balance}).  All regressions account for the randomization design (i.e., they include strata fixed effects) and include enumerator fixed effects. Standard errors are clustered at the school level. \sym{*} \(p<0.10\), \sym{**} \(p<0.05\), \sym{***} \(p<0.01\)
\end{tablenotes}
\end{threeparttable}
\end{table}
\end{center}

\subsection{Heterogeneity}\label{sec:HE}

This section explores heterogeneous treatment effects on management practices by schools' (and principals') baseline characteristics. Overall, there is little evidence of heterogeneity. Specifically, we estimate the following equation:

\begin{eqnarray}
Y_{isg} &=& \alpha_g + \beta_{1} treatment_{s} + \beta_{2} treatment_{s} \times c_{s}+\beta_3 c_{s} + \varepsilon_{isg} \label{e:a4}
\end{eqnarray}

where $c_s$ denotes the school characteristics of which we wish to measure heterogeneity, and $\beta_2$ allows us to test whether there is any differential treatment effect. Everything else is as in Equation \ref{e:a3}. We study heterogeneity in schools' baseline management quality, marginalization index, and principals' gender and tenure. Overall, we find no evidence of heterogeneity in management practices (DWMS) or learning outcomes (see Tables \ref{het:dwms} and \ref{het:learning}).

We also study whether there is heterogeneity by whether there was a change in the school's principal between 2015 and 2018. We first assess that the treatment did not have an impact on principal turnover itself (see Table \ref{tab:cambio}), but note that $sim$43\% of schools change principals at some point in those three years. While high principal turnover may be a barrier to improving learning outcomes \cite{miller2013principal,Bartanen2019}, there is no heterogeneity in treatment effects on management practices or learning outcomes by teacher turnover (see Table \ref{het:cambio}).

\section{Conclusions}\label{sec:conclusion}
Recent studies have identified the pivotal role that managerial practices play in helping an organization achieve its objectives \cite{Bender2018}, and the education sector is no exception. This paper reports some of the first experimental evidence of the relative effectiveness of two interventions to improve school management in a developing country. We randomly assigned a group of public primary schools in seven Mexican states to receive training either directly from professional trainers or a ``train the trainer'' cascade model. Compared to indirect training, direct training improved school principals' managerial capacity but failed to improve learning outcomes significantly.  To improve student learning in the short term, a management intervention may need to have a greater impact on school principals' managerial capacities.

However, given the cost of the ``direct training'' intervention ($\sim$470 USD per school, see Appendix \ref{sec:details_cost}), the marginal dollar in  Mexico might be better spent on interventions that focus on improving pedagogy (e.g., teaching at the right level, teacher content and pedagogical training) and improving teacher accountability \cite{Kremer2013,Glewwe2016,snilstveit2016impact}.

\bibliographystyle{apacite}
\bibliography{PEC_Bib}
\appendix
\newpage
\renewcommand\thefigure{\thesection.\arabic{figure}}
\renewcommand\thetable{\thesection.\arabic{table}}
\renewcommand\thepage{\thesection.\arabic{page}}
\setcounter{page}{1}
\setcounter{figure}{0}
\setcounter{table}{0}
\section{Online Appendix for ``School management, grants, and test scores: Experimental Evidence from Mexico'' by Bedoya, de Hoyos, Romero, Silveyra and Yanez-Pagans}

\subsection{Additional tables and figures}
\begin{figure}[H]
\centering
\caption{States participating in the impact evaluation \label{fig:mapa}}
\includegraphics[width=0.7\textwidth]{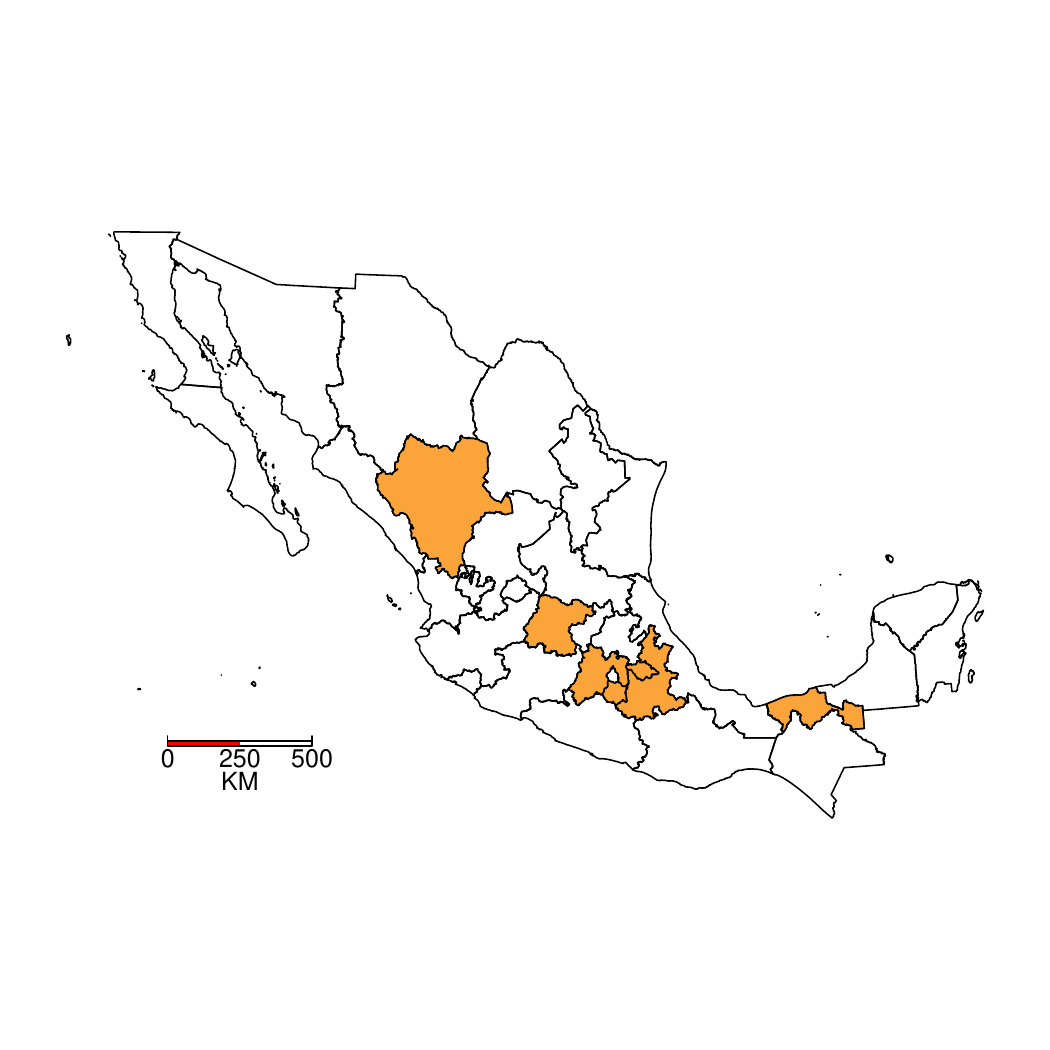}
\begin{minipage}{\textwidth}
\footnotesize{\emph{Note: Geographical information on the administrative areas of Mexico comes from \citeA{INEGI}. Figure \ref{fig:treatment_state} provides the distribution of schools within each state. }}
\end{minipage}
\end{figure}

\begin{figure}[H]
\centering
\caption{Distribution of management practices in Brazil, India, Mexico, and the US \label{fig:comparison}}
\includegraphics[width=0.7\textwidth]{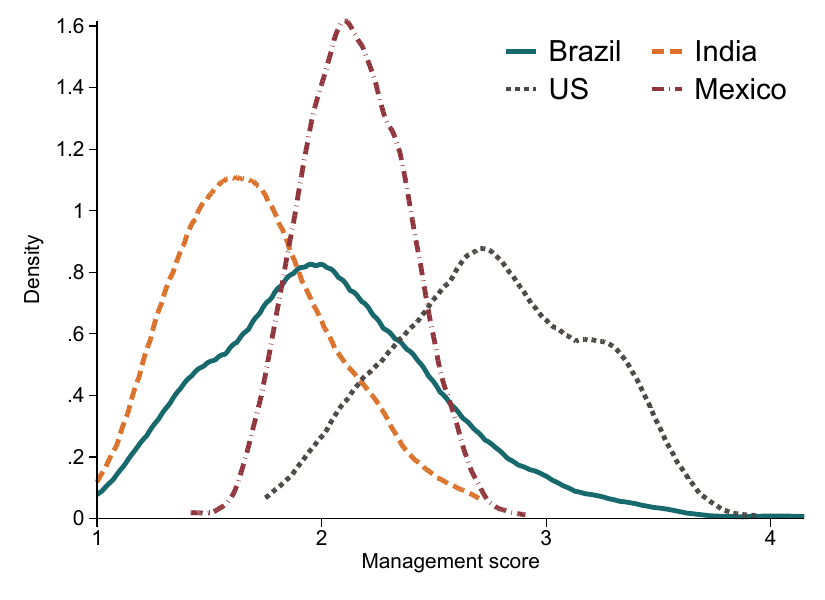}
\begin{minipage}{\textwidth}
\footnotesize{\emph{Note: Distribution of management practices from Brazil, India, and the US is based on the replication data of \citeA{Bloom2015}. The distribution of management practices from Mexico comes from our baseline data collected in 2015.}}
\end{minipage}
\end{figure}

\begin{center}
\begin{table}[H]
\caption{Balance between schools in the experimental sample and other schools\label{tab:balance_external}}
\centering
\begin{threeparttable}
\begin{tabular}{lccc}
\toprule
& (1) & (2) & (3) \\
& \multicolumn{2}{c}{\textbf{Mean}} & \textbf{Difference} \\
\cmidrule(lr){2-3}\cmidrule(lr){4-4}
Variable & Participant & Non-participant & (1)-(2) \\
\midrule
\input{tables/Balance_PyNP_allSchools.tex}
\midrule
Observations &\input{tables/N_T_estu_Participa}  & \input{tables/N_T_estu_NoParticipa} & \input{tables/N_T_estu_Dif_NPvsP} \\
\bottomrule
\end{tabular}
\begin{tablenotes}
\footnotesize
\item This table presents the mean and standard error of the mean (in parentheses) for schools not in the experiment (Column 1) and those in the experiment (Column 2). Column 3 shows the mean difference between participant and non-participant schools, as well as the standard error of the difference, clustered at the school level. Achievement level (L) refers to PLANEA exam results, which are scored from L-I (lowest) to L-IV (highest). Marginalization is a variable coded 1 for areas that have a ``high'' or ``very high'' marginalization, and 0 otherwise according to CONAPO. Urbanization is coded 1 for schools located in an urban area, and 0 otherwise. The number of students and teachers is taken from \textit{Formato 911} from the year 2015. \sym{*} \(p<0.10\), \sym{**} \(p<0.05\), \sym{***} \(p<0.01\)
\end{tablenotes}
\end{threeparttable}
\end{table}
\end{center}

\begin{center}
       	\begin{table}[H]
                   	\caption{Balance between schools with and without a DWMS audio file\label{tab:balance_reescuchas}}
                   	\centering
                   	\begin{threeparttable}
                               	\begin{tabular}{lccc}
                                           	\toprule
                                           	& (1) & (2) & (3) \\
                                           	& \multicolumn{2}{c}{\textbf{Mean}} & \textbf{Difference} \\
                                           	\cmidrule(lr){2-3}\cmidrule(lr){4-4}
                                           	Variable & No DWMS Audio & DWMS Audio & (1)-(2) \\
                                           	\midrule
                                           	\input{tables/Balance_reescucha.tex}
                                           	\midrule
                                           	Observations &\input{tables/N_T_estu_NoRee}  & \input{tables/N_T_estu_Ree} & \input{tables/N_T_estu_Dif_NRvsR} \\
                                           	\bottomrule
                               	\end{tabular}
                               	\begin{tablenotes}
                                           	\footnotesize
                                           	\item This table presents the mean and standard error of the mean (in parentheses) for schools without audio for the DWMS endline interview (Column 1) and schools with it (Column 2). Column 3 shows the mean difference between both types of schools, as well as the standard error of the difference, clustered at the school level. Achievement level (L) refers to PLANEA exam results, which are scored from L-I (lowest) to L-IV (highest). Marginalization is a variable coded 1 for areas that have a ``high'' or ``very high'' marginalization, and 0 otherwise according to CONAPO. Urbanization is a variable coded 1 for schools located in an urban area and 0 otherwise. The number of students and teachers is taken from \textit{Formato 911} for the year 2015. \sym{*} \(p<0.10\), \sym{**} \(p<0.05\), \sym{***} \(p<0.01\)
                               	\end{tablenotes}
                   	\end{threeparttable}
       	\end{table}
\end{center}

\begin{center}
       	\begin{table}[H]
                   	\caption{Differences in the likelihood of a DWMS audio file at the endline by school characteristics\label{tab:Balance_reescucha_DID}}
                   	\centering
                   	\begin{threeparttable}
                               	\begin{tabular}{lccc}
                                           	\toprule
                                           	& (1) & (2) & (3) \\
                                           	& \multicolumn{3}{c}{\textbf{DWMS Audio}} \\
                                           	\midrule
                                           	\input{tables/Balance_reescucha_DID.tex}
                                           	\bottomrule
                               	\end{tabular}
                               	\begin{tablenotes}
                                           	\footnotesize
                                           	\item This table presents the effect of different school characteristics on the likelihood the audio for the endline was usable. Achievement level (L) refers to PLANEA exam results, which are scored from L-I (lowest) to L-IV (highest). Marginalization is a variable coded 1 for areas that have a ``high'' or ``very high'' marginalization, and 0 otherwise according to CONAPO. Urbanization is a variable coded 1 for schools located in an urban area and 0 otherwise. The number of students and teachers is taken from \textit{Formato 911} for the year 2015. All regressions take into account the randomization design (i.e., include strata fixed effects). Standard errors are clustered at the school level. \sym{*} \(p<0.10\), \sym{**} \(p<0.05\), \sym{***} \(p<0.01\)
                               	\end{tablenotes}
                   	\end{threeparttable}
       	\end{table}
\end{center}

\begin{center}
\begin{table}[H]
\centering
\caption {Principal self-reported information from 2018 PLANEA-Contexto surveys}\label{tab:contexto}
\centering
\begin{threeparttable}
\setlength\tabcolsep{3pt}
\begin{tabular}{lccc}
                   	\toprule
                   	& (1)    	& (2)    	& (3)                      	\\
                   	& \multicolumn{2}{c}{\textbf{Mean (SD)}}                          	& \multicolumn{1}{c}{\textbf{Difference}} \\
                   	\cmidrule(lr){2-3}\cmidrule(lr){4-4}   & Train the trainer & Direct training &  (2)-(1)     	 \\
                   	\midrule
                   	\multicolumn{4}{l}{\textbf{Panel A: Courses or counseling on how to carry out school director duties}}\\
                   	\addlinespace
                   	\expandableinput tables/PlaneaContexto_Cursos.tex
                   	\midrule
                   	\multicolumn{4}{l}{\textbf{Panel B: Actions taken often or very often during the past 12 months}}\\
                   	\addlinespace
                   	\expandableinput tables/PlaneaContexto_Actions.tex
                   	
                   	\midrule
                   	Observations & \input{tables/N_Cursos_General_Control}  & \input{tables/N_Cursos_General_PecPlus} & \input{tables/N_Cursos_General_Dif2} \\
\bottomrule
\end{tabular}
\begin{tablenotes}
\footnotesize
\item This table presents the means and standard deviations (in parentheses) for ``train the trainer'' (Column 1) and ``direct training'' schools (Column 2). Column 3 presents the differences between groups, taking into account the randomization design (i.e., including strata fixed effects); standard errors (in parentheses) are clustered at the school level. Data come from PLANEA-Contexto questionnaires completed by school principals. Panel A includes self-reported information about courses or counseling on carrying out school director duties ever taken or in the past 12 months. Panel B indicates how often the principal engages in different practices (often and very often are coded 1, while sometimes and never are coded 0). ``Activities to improve learning'' is the teacher's self-reported frequency of taking any action to improve learning or the curriculum, including classroom observations, teacher evaluations, student evaluations, and acting as a tutor for teachers to improve pedagogical practices. ``Classroom observations'' is the self-reported frequency of such observations. ``Help teachers improve pedagogical practice'' is the self-reported frequency with which the principal helps the teacher improve their pedagogical practices. ``Provide parents with performance information'' is the self-reported frequency with which the teacher provides parents with school and student performance information.  \sym{*} \(p<0.10\), \sym{**} \(p<0.05\), \sym{***} \(p<0.01\)

\end{tablenotes}
\end{threeparttable}
\end{table}
\end{center}

\begin{center}
\begin{table}[H]
\centering
\caption{Association between DWMS components and test scores at baseline across all schools}\label{tab:DWMS_Detailed_2015}
\centering
\begin{threeparttable}
\begin{tabular}{lcccc}
                   	\toprule
                   	& (1)   	 & (2)    	& (3)                     	& (4)       	\\
                   	& \multicolumn{4}{c}{\textbf{PLANEA 2015 scores}}   \\
                   	\midrule
                   	&        	&        	&                         	&                  	\\
                   	\input{tables/DWMS_2015_Detailed.tex}
\bottomrule
       	\end{tabular}
\begin{tablenotes}
\footnotesize
\item  This table presents the conditional correlation between DWMS components  and student test scores at baseline across all schools. All regressions control for strata fixed effects, the number of pupils in the school, the pupil--teacher ratio, the marginalization index, and enumerator fixed effects. Standard errors are clustered at the school level. \sym{*} \(p<0.10\), \sym{**} \(p<0.05\), \sym{***} \(p<0.01\)
\end{tablenotes}
\end{threeparttable}
\end{table}
\end{center}
\begin{center}
\begin{table}[H]
\centering
\caption{Effects on learning outcomes}\label{tab:learning_robust}
\centering
\begin{threeparttable}
\begin{tabular}{lcccc}
                   	\toprule
                               	
                   	& (1) 	& (2)  	& (3) 	& (4) 	\\
                   	&      	\multicolumn{4}{c}{\textbf{PCA score}}\\
                   	\midrule
                   	Direct training
\input{tables/Resultados_PEC_PLUSVSPECESTR_robust.tex}
\midrule
Lagged scores & No & Yes & Yes & Yes \\
Student controls  & No & No & Yes & Yes \\
School controls & No & No & No & Yes \\
                   	\bottomrule
\end{tabular}
\begin{tablenotes}
\footnotesize
\item This table presents the treatment effects on learning outcomes (measured using PLANEA scores). The outcome is a composite index across subjects. All regressions take into account the randomization design (i.e., include strata fixed effects). "Lagged scores" indicates whether school average test scores from 2015 are included as controls. "Student controls" indicates whether age and gender are included as controls. "School controls" indicates whether the following controls are included: whether the school has a day shift, whether a primary school is intended to serve an indigenous population, the school's age, whether the school is located in an urban area, and the  marginalization index  of the school's municipality.  Standard errors are clustered at the school level. \sym{*} \(p<0.10\), \sym{**} \(p<0.05\), \sym{***} \(p<0.01\)
\end{tablenotes}
\end{threeparttable}
\end{table}
\end{center}

\begin{center}
\begin{table}[H]
\centering
\caption{Effect of DWMS on learning outcomes: Instrumental variable approach}\label{tab:IV}
\centering
\begin{threeparttable}
\begin{tabular}{lcccc}
                   	\toprule
                   	& (1) 	& (2)  	& (3) 	& (4) 	\\
                   	& Math	& Language & Average & PCA 	\\
                   	\midrule
                   	DWMS
\input{tables/Resultados_IV.tex}
                   	\bottomrule
\end{tabular}
\begin{tablenotes}
\footnotesize
\item This table presents the effects of increasing the DWMS on learning outcomes (measured using PLANEA scores). We instrument the DWMS with the treatment assignment. The underlying assumption is that the DWMS completely captures any effect the treatment assignment might have on test scores. The first stage is presented in Panel A, Table \ref{tab:management_learning}. The outcomes are math test scores (Column 1), language test scores (Column 2), the average across subjects (Column 3), and a composite index across subjects (Column 4). All regressions take into account the randomization design (i.e., include strata fixed effects). Standard errors are clustered at the school level. \sym{*} \(p<0.10\), \sym{**} \(p<0.05\), \sym{***} \(p<0.01\)
\end{tablenotes}
\end{threeparttable}
\end{table}
\end{center}

\begin{center}
\begin{table}[H]
\centering
\caption{Effects on other outcomes}\label{tab:other}
\centering
\begin{threeparttable}
\begin{tabular}{lccc}
                   	\toprule
                   	& (1) & (2) & (3)   \\
                   	&  Pass rate & Repetition rate & Enrollment \\
                   	\midrule
Direct training \input{tables/Resultados_eficiencia_1.tex}
                   	\bottomrule
                   	\end{tabular}
                   	\begin{tablenotes}
\footnotesize
\item This table presents the treatment effects on the percentage of students who successfully complete their grade and can progress to the next one  (pass rate in Column 1), the percentage of students that repeat a grade (Column 2), and the total number of students enrolled (Column 3). All outcomes refer to the 2017--2018 school year.  All regressions take into account the randomization design (i.e., include strata fixed effects).  Standard errors are clustered at the school level. \sym{*} \(p<0.10\), \sym{**} \(p<0.05\), \sym{***} \(p<0.01\)
\end{tablenotes}
\end{threeparttable}
\end{table}
\end{center}

\begin{center}
       	\begin{table}[H]
                   	\caption{Balance between schools who answered the Stallings' implementation survey and those that did not \label{tab:balance_stalling}}
                   	\centering
                   	\begin{threeparttable}
                               	\begin{tabular}{lccc}
                                           	\toprule
                                           	& (1) & (2) & (3) \\
                                           	& \multicolumn{2}{c}{\textbf{Mean}} & \textbf{Difference} \\
                                           	\cmidrule(lr){2-3}\cmidrule(lr){4-4}
                                           	Variable & Answered  & No survey  &  \\
                                           	 &  survey &  answer & (1)-(2) \\
                                           	\midrule
                                           	\input{tables/Balance_Obseracion.tex}
                                           	\midrule
                                           	Observations &\input{tables/N_T_estu_Obs}  & \input{tables/N_T_estu_NoObs} & \input{tables/N_T_estu_Dif_NOvsO} \\
                                           	\bottomrule
                               	\end{tabular}
                               	\begin{tablenotes}
                                           	\footnotesize
                                           	\item This table presents the mean and standard error of the mean (in parentheses) for schools taking the Stallings implementation and use survey (Column 1) and schools not taking it (Column 2). Column 3 shows the mean difference between participant and non-participant schools, as well as the standard error of the difference, clustered at the school level. Achievement level (L) refers to PLANEA exam scores, which range from L-I (lowest) to L-IV (highest). Marginalization is a variable coded 1 for areas that have a ``high'' or ``very high'' marginalization, and 0 otherwise according to CONAPO. Urbanization is a variable coded 1 for schools located in an urban area and 0 otherwise. The number of students and teachers is taken from \textit{Formato 911} for the year 2015. \sym{*} \(p<0.10\), \sym{**} \(p<0.05\), \sym{***} \(p<0.01\)
                               	\end{tablenotes}
                   	\end{threeparttable}
       	\end{table}
\end{center}

\begin{center}
       	\begin{table}[H]
                   	\caption{Likelihood of answering the Stallings' implementation survey by school characteristics\label{tab:balance_stalling_DID}}
                   	\centering
                   	\begin{threeparttable}
                               	\begin{tabular}{lccc}
                                           	\toprule
                                           	& (1) & (2) & (3) \\
                                           	& \multicolumn{3}{c}{\textbf{Answered Stallings' survey}} \\
                                           	\midrule
                                           	\input{tables/Balance_Obseracion_DID.tex}
                                           	\bottomrule
                               	\end{tabular}
                               	\begin{tablenotes}
                                           	\footnotesize
                                           	\item This table presents the effect of different school characteristics on the likelihood of taking the Stallings' implementation survey by schools characteristics. Achievement level (L) refers to PLANEA exam results, which are scored from L-I (lowest) to L-IV (highest). Marginalization is a variable coded 1 for areas that have a ``high'' or ``very high'' marginalization, and 0 otherwise according to CONAPO. Urbanization is a variable coded 1 for schools located in an urban area and 0 otherwise. The number of students and teachers is taken from \textit{Formato 911} for the year 2015. All regressions take into account the randomization design (i.e., include strata fixed effects). Standard errors are clustered at the school level. \sym{*} \(p<0.10\), \sym{**} \(p<0.05\), \sym{***} \(p<0.01\)
                               	\end{tablenotes}
                   	\end{threeparttable}
       	\end{table}
\end{center}

\begin{center}
       	\begin{table}[H]
                   	\caption{Balance between schools who answered the SisAT's implementation survey and those that did not \label{tab:balance_sisat}}
                   	\centering
                   	\begin{threeparttable}
                               	\begin{tabular}{lccc}
                                           	\toprule
                                           	& (1) & (2) & (3) \\
                                           	& \multicolumn{2}{c}{\textbf{Mean}} & \textbf{Difference} \\
                                           	\cmidrule(lr){2-3}\cmidrule(lr){4-4}
                                           	Variable & Answered  & No survey  &  \\
                                           	 &  survey &  answer & (1)-(2) \\
                                           	\midrule
                                           	\input{tables/Balance_Herramientas.tex}
                                           	\midrule
                                           	Observations &\input{tables/N_T_estu_Herr}  & \input{tables/N_T_estu_NoHerr} & \input{tables/N_T_estu_Dif_NHvsH} \\
                                           	\bottomrule
                               	\end{tabular}
                               	\begin{tablenotes}
                                           	\footnotesize
                                           	\item This table presents the mean and standard error of the mean (in parentheses) for schools taking the SisAT implementation and use survey (Column 1) and schools not taking it (Column 2). Column 3 shows the mean difference between participant and non-participant schools, as well as the standard error of the difference, clustered at the school level. Achievement level (L) refers to PLANEA exam scores, which range from L-I (lowest) to L-IV (highest).  Marginalization is a variable coded 1 for areas that have a ``high'' or ``very high'' marginalization, and 0 otherwise according to CONAPO. Urbanization is a variable coded 1 for schools located in an urban area and 0 otherwise. The number of students and teachers is taken from \textit{Formato 911} for the year 2015. \sym{*} \(p<0.10\), \sym{**} \(p<0.05\), \sym{***} \(p<0.01\)
                               	\end{tablenotes}
                   	\end{threeparttable}
       	\end{table}
\end{center}

\begin{center}
       	\begin{table}[H]
                   	\caption{Differences in the likelihood of answering the SisAT's implementation survey by school characteristics\label{tab:balance_sisat_DID}}
                   	\centering
                   	\begin{threeparttable}
                               	\begin{tabular}{lccc}
                                           	\toprule
                                           	& (1) & (2) & (3) \\
                                           	& \multicolumn{3}{c}{\textbf{Answered SisAT's survey}} \\
                                           	\midrule
                                           	\input{tables/Balance_Herramientas_DID.tex}
                                           	\bottomrule
                               	\end{tabular}
                               	\begin{tablenotes}
                                           	\footnotesize
                                           	\item This table presents the effect of different school characteristics on the likelihood of taking the SisAT's implementation survey by school characteristics. Achievement level (L) refers to PLANEA exam results, which are scored from L-I (lowest) to L-IV (highest). Marginalization is a variable coded 1 for areas that have a ``high'' or ``very high'' marginalization, and 0 otherwise according to CONAPO. Urbanization is a variable coded 1 for schools located in an urban area and 0 otherwise. The number of students and teachers is taken from \textit{Formato 911} for the year 2015. All regressions take into account the randomization design (i.e., include strata fixed effects). Standard errors are clustered at the school level. \sym{*} \(p<0.10\), \sym{**} \(p<0.05\), \sym{***} \(p<0.01\)
                               	\end{tablenotes}
                   	\end{threeparttable}
       	\end{table}
\end{center}

\begin{center}
\begin{table}[H]
                   	\centering
                   	\caption {Heterogeneous effects on management\label{het:dwms}}
                   	\centering
                   	\begin{threeparttable}
                   	
                               	\begin{tabular}{lcccc}
                               	
                                           	\toprule
                                           	 & Management  & Principal   & Principal  & Marginalization \\
                                           	 &  2015 &  gender  & tenure  &  \\
                                           	\midrule
                                           	Direct training
                                           	\input{tables/DWMS_het_1_1.tex}\unskip
                                           	Direct training $\times$ Covariate
                                           	\input{tables/DWMS_het_1_2.tex}\unskip
                                           	Covariate
                                           	\input{tables/DWMS_het_1_3.tex} 
                                           	\bottomrule
                               	\end{tabular}
                               	\begin{tablenotes}
                                           	\footnotesize
                                           	\item  This table shows the results from estimating Equation \ref{e:a4} when the outcome variable is the 2018 DWMS index. "Management 2015" refers to the index calculated with baseline information, "Principal gender" takes a value of 1 for female principals and 0 for males, "Principal tenure" refers to the number of years as principal, and "Marginalization" takes a value of 1 for schools located in areas with high or very high marginalization. All regressions take into account the randomization design---i.e., include strata fixed effects.  Standard errors are clustered at the school level. \sym{*} \(p<0.10\), \sym{**} \(p<0.05\), \sym{***} \(p<0.01\)
                               	\end{tablenotes}
                   	\end{threeparttable}
       	\end{table}
\end{center}
\begin{center}
       	\begin{table}[H]
                   	\centering
                   	\caption {Heterogeneous effects on learning\label{het:learning}}
                   	\centering
                   	\begin{threeparttable}
                   	
                               	\begin{tabular}{lccccc}
                                           	\toprule
                                           	&Student  & Management  & Principal   & Principal  & Marginalization \\
                                           	& gender &  2015 &  gender  & tenure  &  \\
                                           	\midrule
                                           	Direct training
                                           	\input{tables/PLANEA_het_1_1.tex}\unskip
                                           	Direct training $\times$ Covariate
                                           	\input{tables/PLANEA_het_1_2.tex}\unskip
                                           	Covariate
                                           	\input{tables/PLANEA_het_1_3.tex}
                                           	\bottomrule
                               	\end{tabular}
                               	\begin{tablenotes}
                                           	\footnotesize
                                           	\item  This table shows the results from estimating Equation \ref{e:a4} when the outcome variable is the PCA index from math and language 2018 PLANEA scores. "Management 2015" refers to the index calculated with baseline information, "Principal gender" takes a value of 1 for female principals and 0 for males, "Principal tenure" refers to the number of years as principal, and "Marginalization" takes a value of 1 for schools located in areas with high or very high marginalization. All regressions take into account the randomization design---i.e., include strata fixed effects.  Standard errors are clustered at the school level. \sym{*} \(p<0.10\), \sym{**} \(p<0.05\), \sym{***} \(p<0.01\)
                               	\end{tablenotes}
                   	\end{threeparttable}
       	\end{table}
\end{center}

       	\begin{center}
                   	\begin{table}[H]
                               	\centering
                               	\caption {Treatment effect on principal turnover\label{tab:cambio}}
                               	\centering
                               	\begin{threeparttable}
                                           	\begin{tabular}{lc}
                                                       	\toprule
                                                       	& Turnover  \\
                                                       	\midrule
Direct training   \input{tables/Cambio_PEC_PLUSESTRA.tex}
                                                       	\bottomrule
                                           	\end{tabular}
                                           	\begin{tablenotes}
                                                       	\footnotesize
                                                       	\item  This table presents the treatment effects on principal turn over (i=1 if there is a change in the school's principal between 2015 and 2018). All regressions take into account the randomization design---i.e., include strata fixed effects.  Standard errors are clustered at the school level. \sym{*} \(p<0.10\), \sym{**} \(p<0.05\), \sym{***} \(p<0.01\)
                                           	\end{tablenotes}
                               	\end{threeparttable}
                   	\end{table}
       	\end{center}

\begin{center}
\begin{table}[H]
                   	\centering
                   	\caption {Heterogeneous effects of principal turnover\label{het:cambio}}
                   	\centering
                   	\begin{threeparttable}
                   	
                               	\begin{tabular}{lc}
                               	
                                           	\toprule
                                           	\textbf{Panel A}
                                           	 & Management   \\
                                           	\midrule
                                           	Direct training
                                           	\input{tables/CambioDWMS_het_1_1.tex}\unskip
                                           	Direct training $\times$ Principal change
                                           	\input{tables/CambioDWMS_het_1_2.tex}\unskip
                                           	Principal change
                                           	\input{tables/CambioDWMS_het_1_3.tex} 
                                           	\toprule
                                           	\textbf{Panel B}
                                           	 & PLANEA 2018   \\
                                           	\midrule
                                           	Direct training
                                           	\input{tables/CambioPLANEA_het_1_1.tex}\unskip
                                           	Direct training $\times$ Principal change
                                           	\input{tables/CambioPLANEA_het_1_2.tex}\unskip
                                           	Principal change
                                           	\input{tables/CambioPLANEA_het_1_3.tex} 
                                           	\bottomrule

                               	\end{tabular}
                               	\begin{tablenotes}
                                           	\footnotesize
                                           	\item  This table shows the results from estimating Equation \ref{e:a4} when the covariate is principal turnover (a change in the principal between 2015 and 2018). Panel A has as the outcome variable the 2018 DWMS index. Panel B has the PLANEA 2018 score as the outcome variable.  All regressions take into account the randomization design---i.e., include strata fixed effects.  Standard errors are clustered at the school level. \sym{*} \(p<0.10\), \sym{**} \(p<0.05\), \sym{***} \(p<0.01\)
                               	\end{tablenotes}
                   	\end{threeparttable}
       	\end{table}
\end{center}

\subsection{Relationship between management practices and the Stallings classroom observation and SisAT tools}\label{sec:implementation}
Was it reasonable to expect that providing training on two tools would improve managerial practices and test scores?  We address this question by looking at the correlation between the self-reported information on the use of the Stallings classroom observation and SisAT tools on both the DWMS and test scores. As mentioned above, these results should be interpreted with caution since they rely on school principals' self-reported assessments. Beyond measurement error problems, schools that answered the online surveys are statistically different from those that did not in several observable characteristics, including treatment status (see Tables \ref{tab:balance_stalling}--\ref{tab:balance_sisat_DID}). Hence, this section does not attempt to establish a causal relationship between the use of management tools, Stallings and SisAT, and the DWMS or test scores. Instead, the three correlations described in this section are presented for completeness.

First, using both tools is positively correlated with the DWMS (see Table \ref{tab:valora_dwms}). In other words, the more likely principals are to use the management tools,  the higher the DWMS index. Second, ``direct training'' schools are more likely than those that received cascade-style training to implement both tools (see Table \ref{tab:impact_valora}). Thus, the ``direct training'' intervention was more successful than the cascade intervention at encouraging principals to use the management tools. Combining these two results---``direct training'' schools are more likely to use the management tools provided to them, and these tools are correlated with the DWMS---it is unsurprising that the treatment improves DWMS scores (as shown in Panel A, Table \ref{tab:management_learning}). Finally, the self-reported information also shows that the correlation between using the management tools and test scores is not statistically significant (see Table \ref{tab:valora_learning}), which is aligned with the finding that the treatment did not improve learning outcomes (as shown in Panel B, Table \ref{tab:management_learning}).

\begin{table}[H]
       	\centering
       	\caption{Association between DWMS and implementation and use indexes\label{tab:valora_dwms}}
       	\centering
       	\begin{threeparttable}
                   	\begin{tabular}{lcccc} \toprule
& (1) & (2) & (3) & (4) \\
& \multicolumn{4}{c}{\textbf{Management index}} \\
\midrule
\input{tables/valora_1a}
\bottomrule
                   	\end{tabular}
                   	
                   	\begin{tablenotes}
                               	\footnotesize
                               	\item This table presents the conditional correlation between DWMS and implementation and use indexes. The implementation and use indexes are constructed as the simple average of the online survey variables for each element of the intervention. The management index and implementation and use indexes are standardized. All regression controls for strata fixed effects and enumerator fixed effects. Standard errors are clustered at the school level. \sym{*} \(p<0.10\), \sym{**} \(p<0.05\), \sym{***} \(p<0.01\)
                   	\end{tablenotes}
       	\end{threeparttable}
\end{table}   	
\begin{landscape}
\begin{table}[H]       	
       	\centering
       	\caption{Association between learning outcomes and implementation and use indexes\label{tab:valora_learning}}
       	\centering
\begin{threeparttable}
\small
\begin{tabular}{lcccccccccccc}
\toprule
                   	& (1) & (2) & (3) & (4) & (5) & (6) & (7) & (8) & (9) & (10) & (11) & (12) \\
                   	& \multicolumn{4}{c}{\textbf{Math}} & \multicolumn{4}{c}{\textbf{Language}} & \multicolumn{4}{c}{\textbf{Average}} \\
                   	\cmidrule(lr){2-5}\cmidrule(lr){6-9}\cmidrule(lr){10-13}
\input{tables/valora_2a}
\bottomrule
       	\end{tabular}
                   	\begin{tablenotes}
       	\footnotesize
       	\item This table presents the conditional correlation  between learning outcomes and implementation and use indexes. The implementation and use indexes are constructed as the simple average of the online survey variables for each element of the intervention. The learning outcomes and implementation and use indexes are standardized. All regressions control for strata fixed effects. Standard errors are clustered at the school level. \sym{*} \(p<0.10\), \sym{**} \(p<0.05\), \sym{***} \(p<0.01\)
\end{tablenotes}
       	\end{threeparttable}
\end{table}
\end{landscape}

\begin{landscape}
       	\begin{center}
                   	\begin{table}[H]
                               	\centering
                               	\caption {Treatment on Stallings and SisAT implementation and use\label{tab:impact_valora}}
                               	\centering
                               	\begin{threeparttable}
                                           	\begin{tabular}{lcccc}
                                                       	\toprule
                                                       	& Implementation index Stallings & Use index Stallings  & Implementation index SisAT  & Use index SisAT \\
                                                       	\midrule
Direct training   \input{tables/Valora_1.tex}
                                                       	\bottomrule
                                           	\end{tabular}
                                           	\begin{tablenotes}
                                                       	\footnotesize
                                                       	\item  Both the implementation and use indexes are constructed as the simple average of the online survey variables for each element of the intervention. All regressions take into account the randomization design---i.e., include strata fixed effects.  Standard errors are clustered at the school level. \sym{*} \(p<0.10\), \sym{**} \(p<0.05\), \sym{***} \(p<0.01\)
                                           	\end{tablenotes}
                               	\end{threeparttable}
                   	\end{table}
       	\end{center}
       	
\end{landscape}

 \subsection{Additional details on the experimental design}\label{sec:experimental_details}

The sampling strategy and final criteria for selecting schools to participate in the experiment varied slightly across the seven participating states. A total of 1,496 schools were in the original experimental design assigned to one of three groups: (1) ``train the trainer'' schools, which received a school grant and school principals' managerial training using the cascade model ($n=599$), (2) ``direct training'' schools, which received a school grant and school principals' managerial training delivered by professional trainers ($n=698$); and (3) a ``no grants'' group, which received school principals' managerial training using the cascade model ($n=199$). Table \ref{tab:summary_intervention} summarizes the interventions received by the three groups included in our research design. In this paper, we focus on the difference between the ``direct training'' and ``train the trainer'' schools.

\begin{table}[H]
\caption{Summary of the three experimental groups\label{tab:summary_intervention}}
\begin{tabular}{lccc}
\toprule                                                                     
& Direct  & Train the  & No  \\
&  training & trainer & grants \\
\midrule
\multicolumn{4}{l}{\textbf{School budgetary autonomy}}	                                                                                                     \\
School cash grant & Yes  	& Yes &     	\\
\midrule
\multicolumn{4}{l}{\textbf{School principal managerial training}}                          	                                                     \\
Classroom observation  + training by professionals & Yes  	&     &     	\\
Classroom observation  + training via the cascade                          	&      	& Yes & Yes 	\\
Foundational skills measurement  + training by professionals & Yes  	& 	&     	\\
Foundational skills measurement  + training via the cascade                           &      	& Yes & Yes 	\\
\bottomrule
\end{tabular}
\end{table}

\begin{figure}[H]
\centering
\caption{Geographical distribution of the treatment assignment by state\label{fig:treatment_state}}
\begin{subfigure}{0.32\textwidth}
\centering
\includegraphics[width=\textwidth]{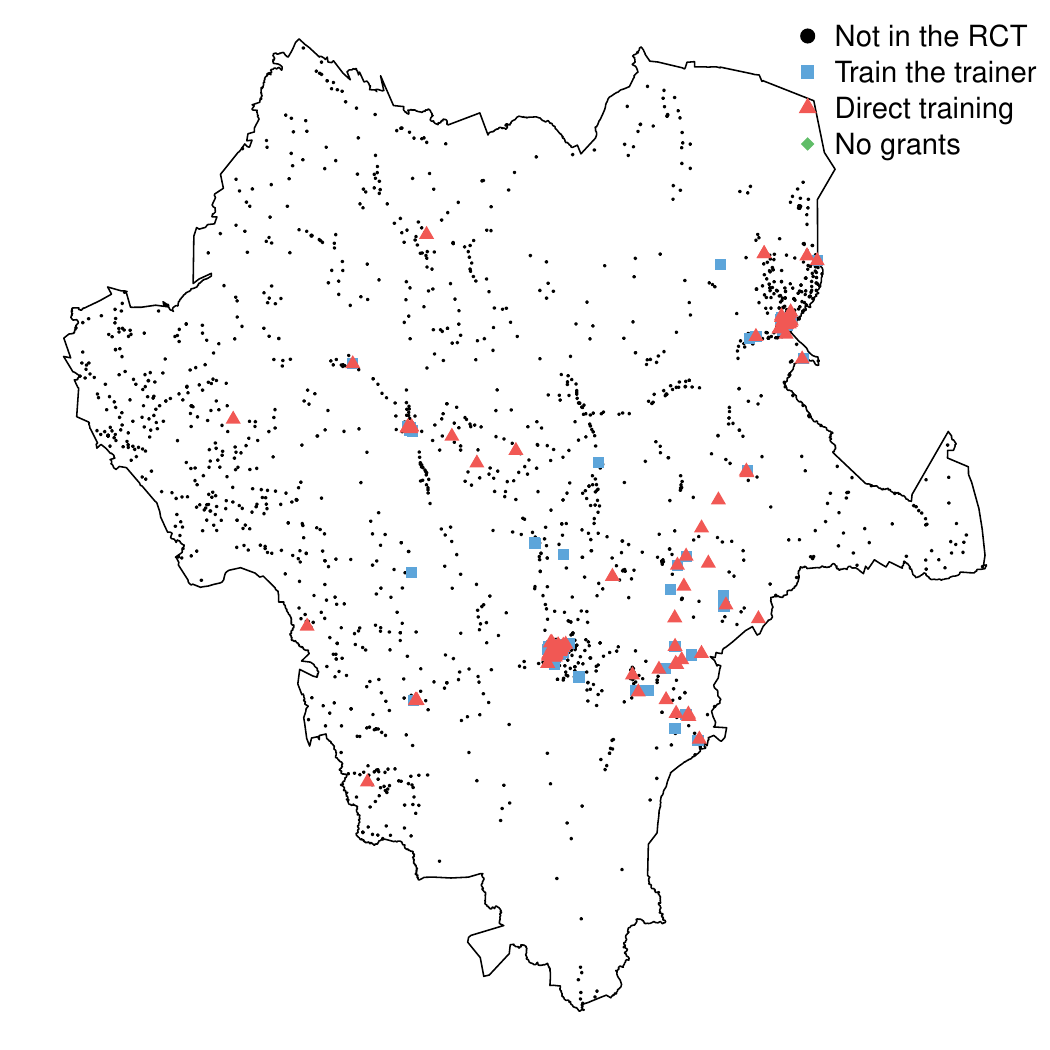}
\caption{Durango\label{fig:Mapa_Treatments_Durango}}
\end{subfigure}
\begin{subfigure}{0.32\textwidth}
\centering
\includegraphics[width=\textwidth]{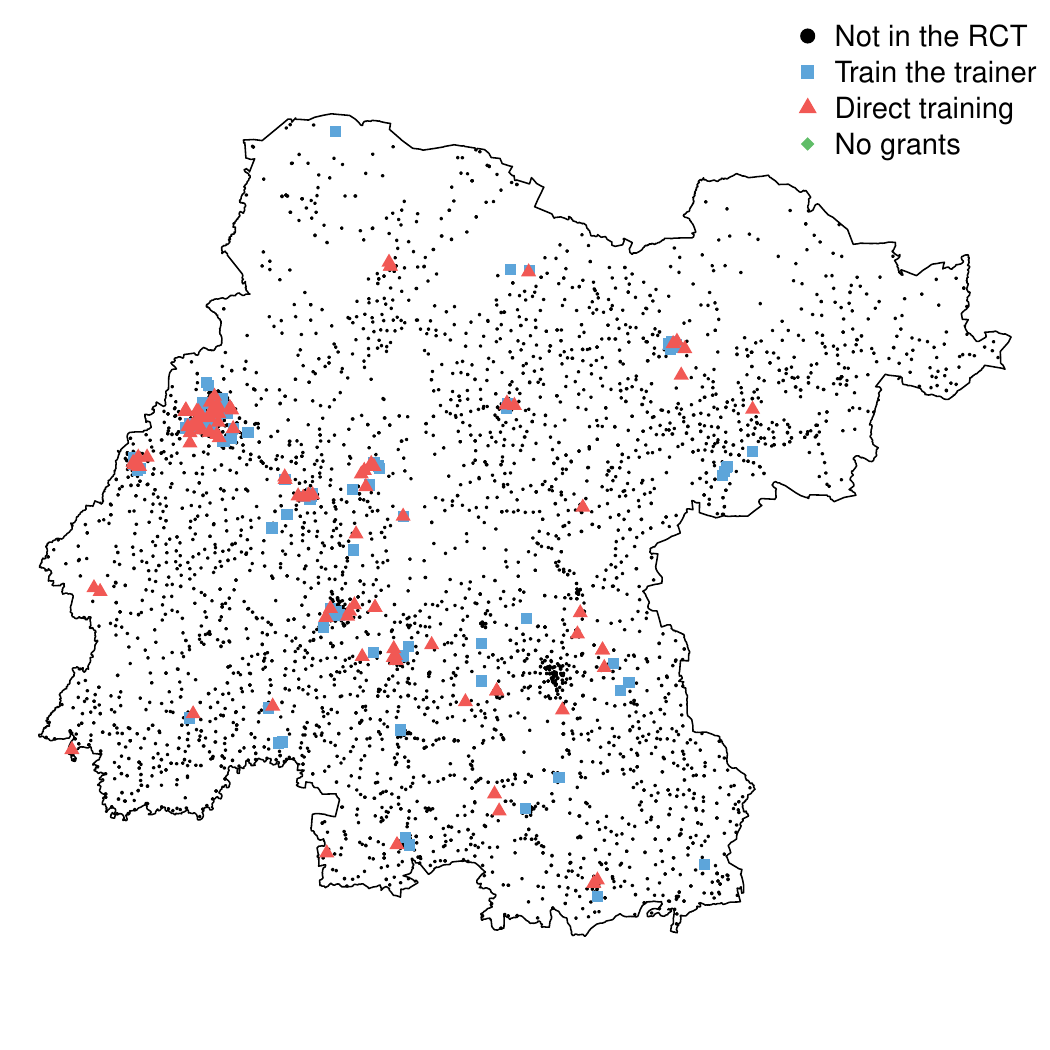}
\caption{Guanajuato\label{fig:Mapa_Treatments_Guanajuato}}
\end{subfigure}
\begin{subfigure}{0.32\textwidth}
\centering
\includegraphics[width=\textwidth]{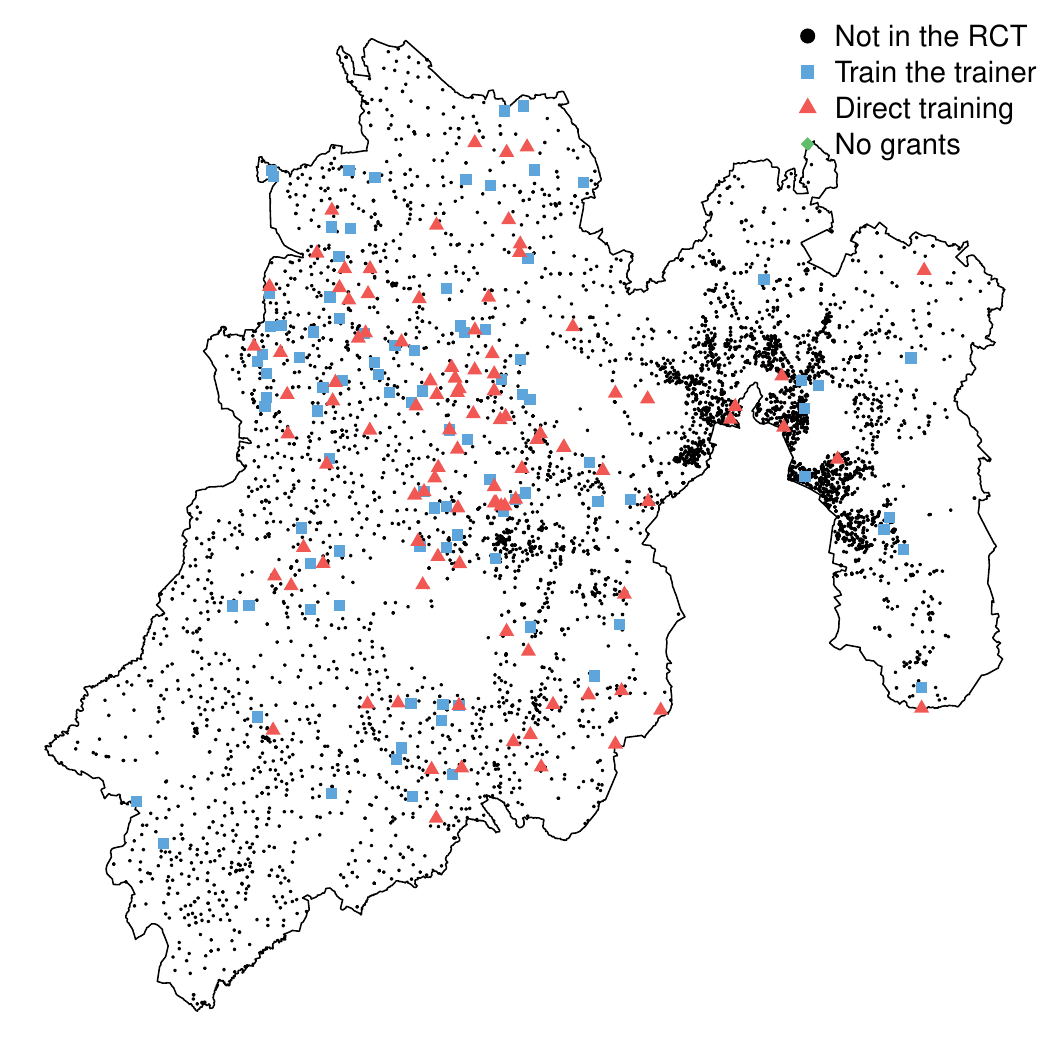}
\caption{Estado de M\'exico -- 1\label{fig:Mapa_Treatments_Mexico1}}
\end{subfigure}
\begin{subfigure}{0.32\textwidth}
\centering
\includegraphics[width=\textwidth]{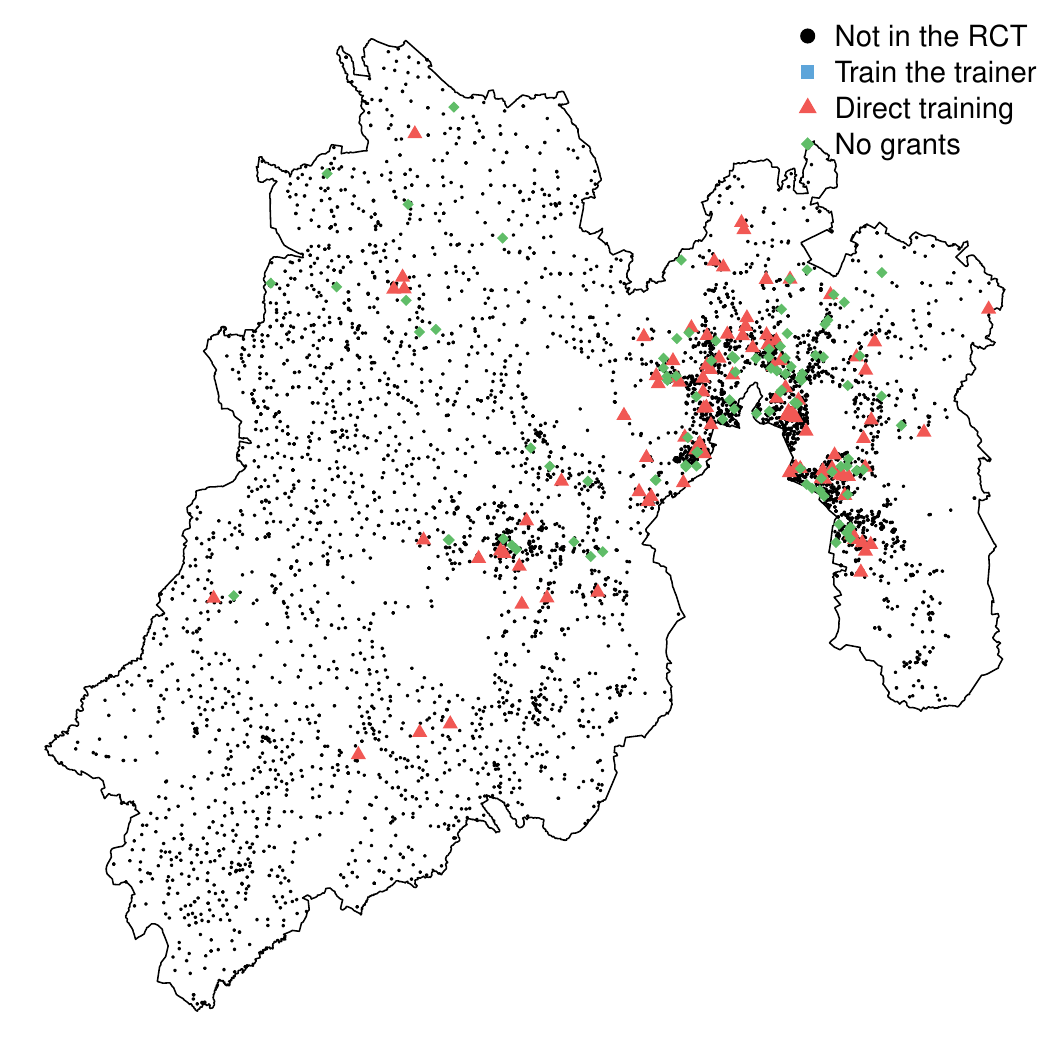}
\caption{Estado de M\'exico --  2\label{fig:Mapa_Treatments_Mexico2}}
\end{subfigure}
\begin{subfigure}{0.32\textwidth}
\centering
\includegraphics[width=\textwidth]{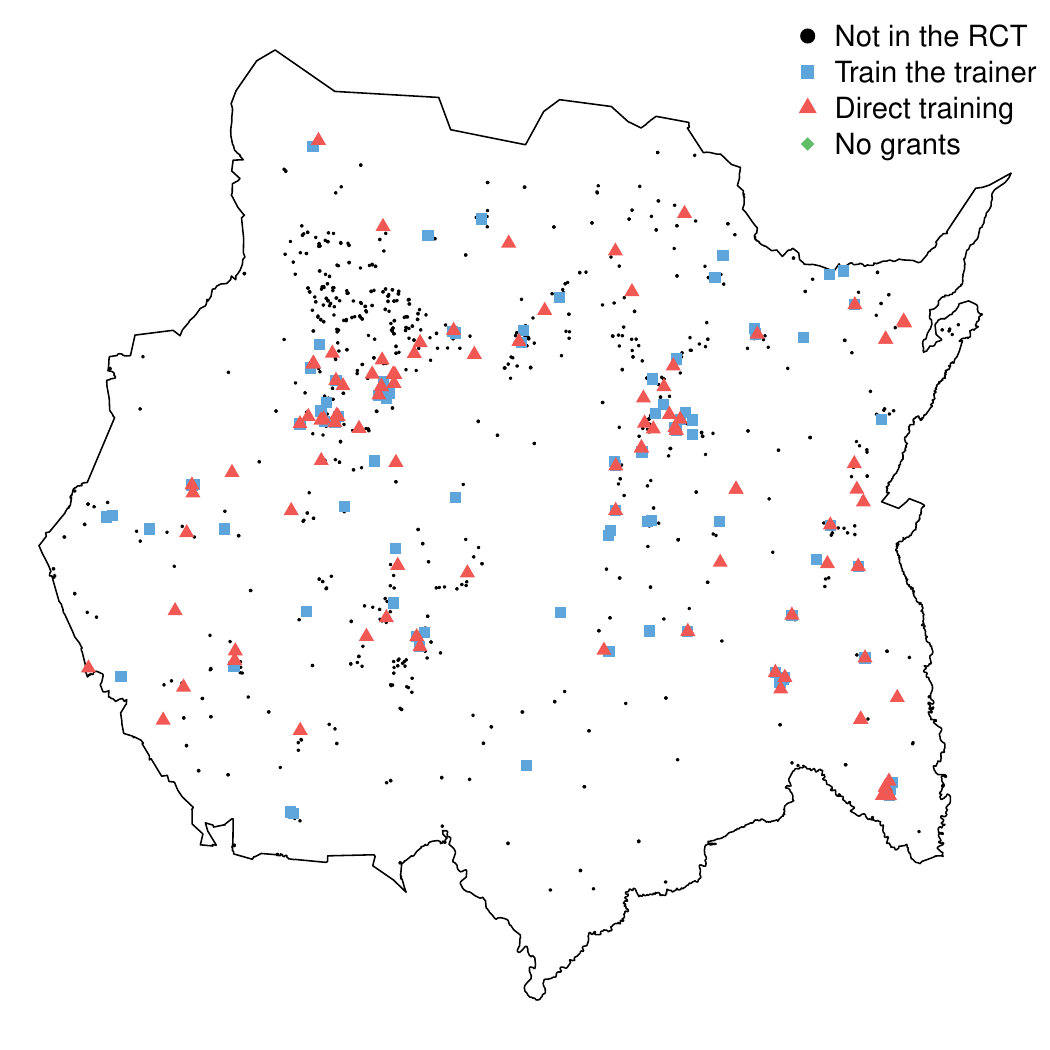}
\caption{Morelos\label{fig:Mapa_Treatments_Morelos}}
\end{subfigure}
\begin{subfigure}{0.32\textwidth}
\centering
\includegraphics[width=\textwidth]{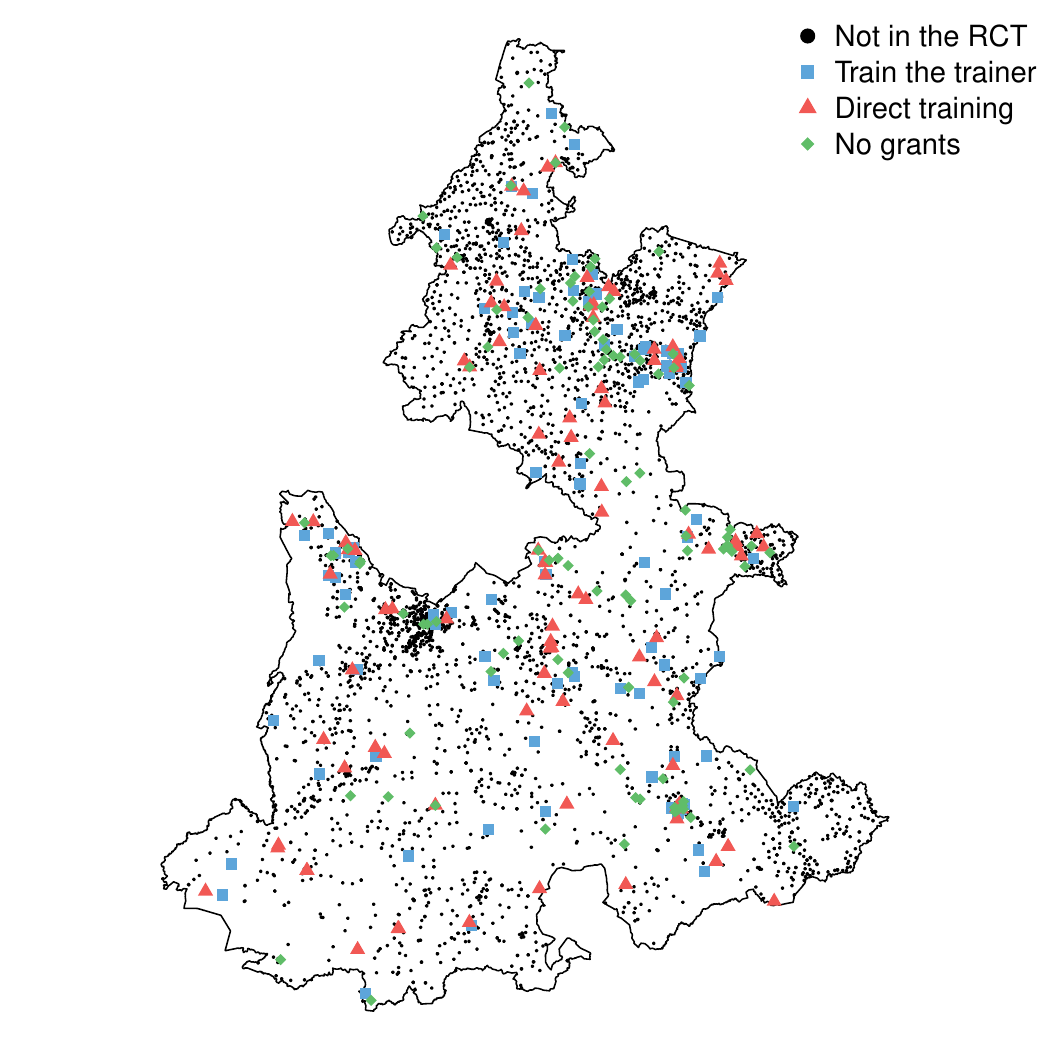}
\caption{Puebla\label{fig:Mapa_Treatments_Puebla}}
\end{subfigure}
\begin{subfigure}{0.32\textwidth}
\centering
\includegraphics[width=\textwidth]{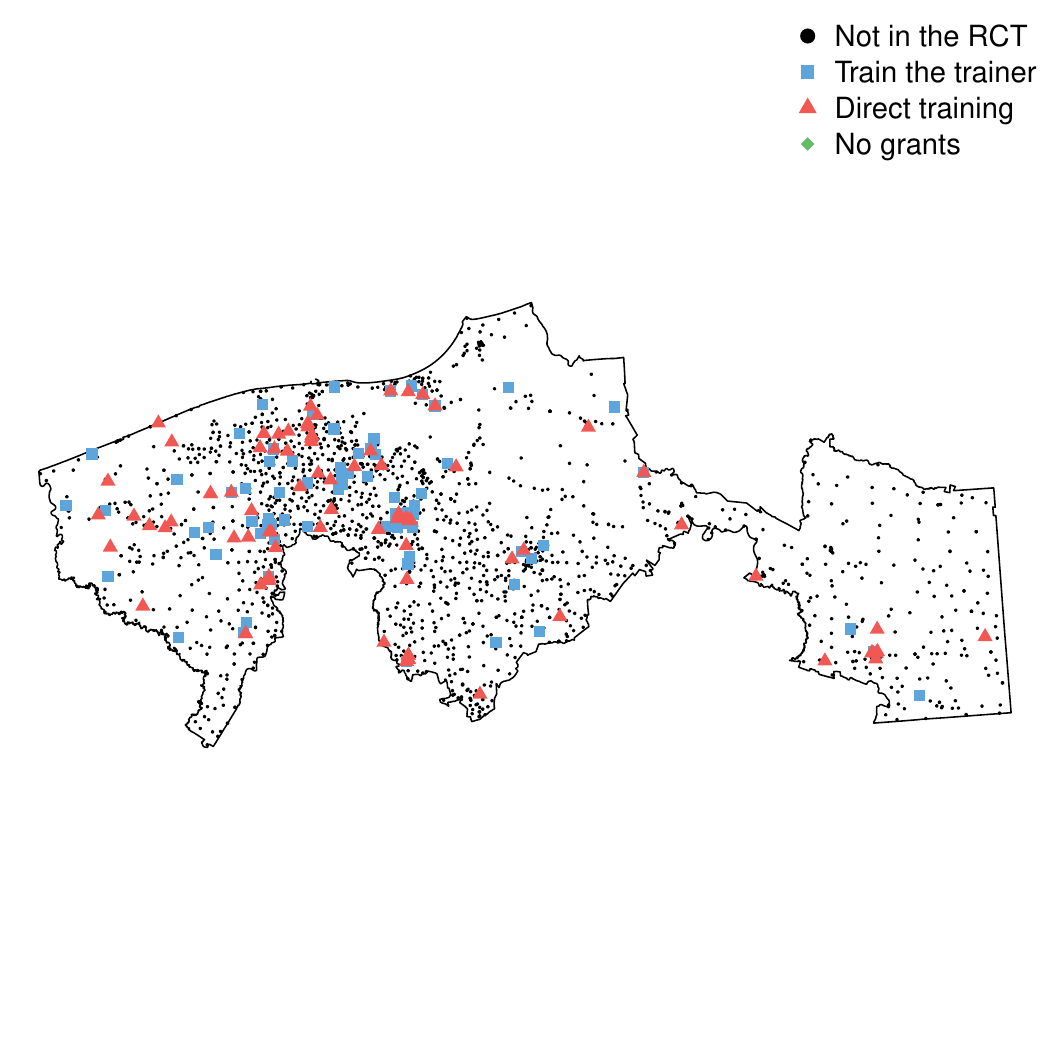}
\caption{Tabasco\label{fig:Mapa_Treatments_Tabasco}}
\end{subfigure}
\begin{subfigure}{0.32\textwidth}
\centering
\includegraphics[width=\textwidth]{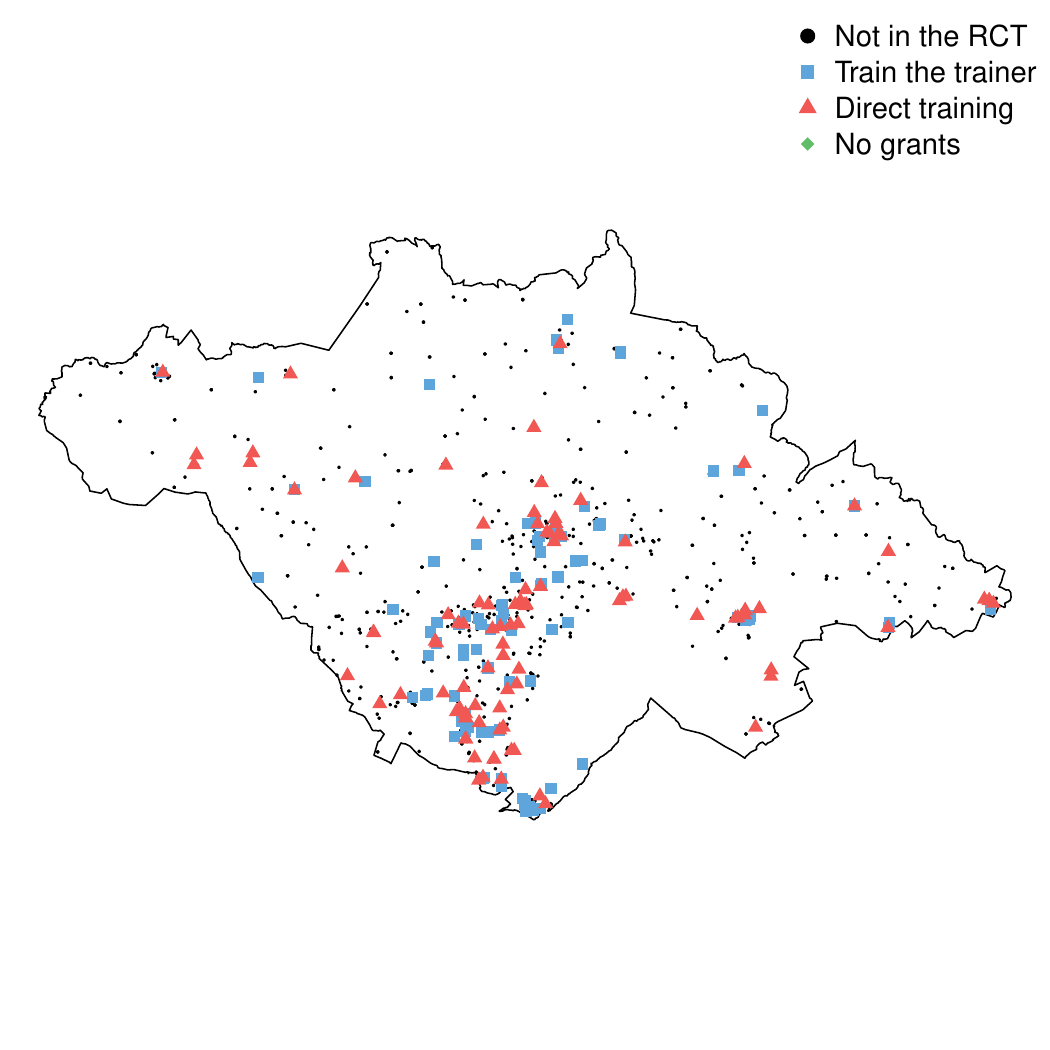}
\caption{Tlaxcala\label{fig:Mapa_Treatments_Tlaxcala}}
\end{subfigure}
\begin{minipage}{0.98\textwidth}
\end{minipage}
\end{figure}

Estado de M\'exico and Puebla had all three types of schools (``train the trainer,'' ``direct training,'' and ``no grants''), while the other five states had only ``direct training'' and ``train the trainer'' schools. In Estado de M\'exico, due to its large number of eligible schools, the local authorities decided to have two experiments. In one experiment, schools were randomly assigned to either ``train the trainer'' or ``direct training''.\footnote{Schools in this experiment are not a representative sample of schools in the state. They are larger than average, more likely to be in rural areas (see Figure \ref{fig:Mapa_Treatments_Mexico1}), and have below-average achievement levels.} In the second experiment (not part of the main sample in this paper), we sampled 200 schools that did not participate in the first experiment from the metropolitan area of Mexico City and randomly assigned them to either ``direct training'' or ``no grants.''\footnote{Since all eligible schools in the first call for applications had already been notified that they were selected to participate in the program, in order to have a control group, state-level education authorities issued a second call for applications. These schools are mainly in urban areas of Estado de M\'exico (see Figure \ref{fig:Mapa_Treatments_Mexico2}) in what is considered the greater metropolitan area of Mexico City.}

In Puebla, schools were stratified based on their locality's marginalization (high/low) and whether they were urban or rural. A random sample of 300 primary schools---proportional to the group's size---was selected to participate in the experiment. We ranked schools within each group based on their enrollment. We assigned schools in a repeating sequence to ``train the trainer,'' ``direct training,'' or ``no grants''; the order in which the sequence began was randomized.

In Morelos, Tlaxcala, Guanajuato, Tabasco, and Durango, eligible public primary schools were randomly assigned to either ``train the trainer'' or ``direct training.'' The sample sizes were 130, 110, 200, 165, and 200 schools, respectively.

\begin{table}[H]
\centering
\caption{Treatment assignment by state}\label{tab:randomization}
\centering
\begin{threeparttable}
\centering
\small
\begin{tabular}{lHHcccp{8cm}}
\toprule
\multicolumn{1}{c}{State}        	& Experiment & Schools & Train the  & Direct  & No  & \multicolumn{1}{c}{Blocking}                  	\\
      	&  &  &   trainer & training & grants  &                   	\\
\midrule
Durango          & 1      	& 200 	& 100 & 100  	& 0   	& None.                       	\\
Estado de M\'exico --1 & 1      	& 200 	& 100 & 100  	& 0   	& None.                 	      \\
Estado de M\'exico --2 & 2      	& 200 	& 0   & 100  	& 100 	& None.                       	\\
Morelos      	& 1      	& 200 	& 100 & 100  	& 0   	& Blocking by school level. 130 primary schools and 70 secondary schools in separate blocks.            	\\
Tlaxcala     	& 1      	& 200 	& 100 & 100  	& 0   	& Blocking by school level. 110 primary schools and 90 secondary schools in separate blocks.              	\\
Guanajuato   	& 1    	  & 200     & 100 & 100  	& 0   	& 200 schools randomly sampled. Schools were ranked based on enrollment. Odd-ranked schools were assigned to ``train the trainer'' and even-ranked schools were assigned to ``direct training.''                	\\
Tabasco      	& 1      	& 165 	& 83  & 82   	& 0   	& 165 eligible schools (with 60 or more students and 5 or more teachers). Eligible schools were ranked by priority (level 2, 4, 5, or 6) and number of students. Odd-ranked schools were assigned to ``train the trainer'' and even ranked schools were assigned to ``direct training.''    	\\
Puebla       	& 1      	& 300 	& 101 & 100  	& 99  	& 300 eligible schools (60 or more students and 5 or more teachers). Blocks were created based on marginalization and urbanization. For the marginalization categories, the ``very high'' and ``high'' CONAPO classifications were grouped into a single category (``high'' marginalization) and the ``medium,'' ``low'' and ``very low'' CONAPO classifications were grouped into another single category (``not high'' marginalization). \\
\bottomrule
\end{tabular}
\begin{tablenotes}
\footnotesize
\item This table shows the number of schools and, for each design, their distribution among treatment conditions. Note there are two distinct designs for Estado de M\'exico, both of which have 200 schools. Blocking was used in five of the eight designs. While in some states the randomization included secondary schools, in this paper we focused on primary schools as this is the sample for which we have learning outcome data. Since the randomization, in such cases, was stratified by school type (primary vs. secondary), this sample restriction does not invalidate the internal validity of our results.
\end{tablenotes}
\end{threeparttable}
\end{table}
\subsection{Detailed cost calculations}\label{sec:details_cost}

Our analysis includes both variable and fixed costs. The data we use to estimate the costs come from four sources: (i) official program documents, (ii) interviews with implementing staff from the federal government, (iii)  administrative records, and (iv) federal government payroll data.\footnote{All federal employees' salaries in Mexico are published annually on the \textit{Nomina Transparente} website: \url{https://nominatransparente.rhnet.gob.mx/}.} We do not include the direct and indirect costs of implementing the overall \textit{Escuela al Centro} strategy beyond those associated with the ``direct training'' and the ``train the trainer'' interventions. We report the average variable cost of implementing the interventions across the seven participating states. All cost estimates reported are expressed in 2015 USD and correspond to average per-school costs.

Table \ref{tab:ce} summarizes the interventions' total costs, dividing them into variable and fixed costs (staff time).   The total fixed cost of implementing the interventions in ``train the trainer'' and ``direct training'' schools (1,198 schools) over the two years of implementation was approximately 1.75 million USD (1,462 USD per school). This cost includes the salaries of the federal- and state-level field coordination teams, which led the design, implementation, and monitoring of all activities included as part of this impact evaluation.

The largest variable cost was the training provided to school principals to improve their management capacities. This cost includes lodging, transportation, materials, facilities, and catering for beneficiaries. The capacity-building activities were designed around two training programs---one for the Stallings classroom observation and one for the SisAT tool. The implementation of the two training programs with professional trainers, which benefited the ``direct training'' school principals, had an average cost of 472 USD per school---266 USD per school for the Stallings classroom observation tool and 206 USD per school for the SisAT tool. Both of the training programs took place yearly in both years. Each program consisted of a five-day training session led by a team of professional trainers. The professional trainers included staff from the federal education authority (SEP) who had developed the tools.

All schools participating in the impact evaluation (i.e., ``direct training,'' ``train the trainer,'' and ``no grants'') received the training in these tools via the cascade model. The training cost in the ``train the trainer'' model was around 2.4 USD per school.

\begin{table}[H]
                   	\centering
       	\caption{Total cost of implementing the interventions over two years by treatment group (in 2015 USD)\label{tab:ce}}
       	\centering
       	\begin{threeparttable}
       	\begin{tabular}{lcccccc}
       	\toprule
\textbf{Description} & \multicolumn{3}{c}{\textbf{Per-school cost}}  	& \multicolumn{3}{c}{\textbf{Per-student cost}}   	\\
\cmidrule(lr){2-4} \cmidrule(lr){5-7}
                               	& \textbf{Direct training} & \textbf{Train the trainer} & \textbf{Direct training} & \textbf{Train the trainer}  \\
\midrule
\multicolumn{3}{l}{\textbf{Panel A: Fixed cost\tnote{a}} }    	\\
Staff time                                                & 1,462         	& 1,462    	   	      & 5.24          	& 5.24      	\\
\midrule
\multicolumn{3}{l}{\textbf{Panel B: Variable costs} }                                  	\\
Managerial intervention                               	& 472           	& 2.4               	& 1.69          	& 0.001            	\\
\midrule
\textbf{Total}                                            & 1,934        	& 1,464    	          	& 6.93          	& 5.24     	      	\\
\bottomrule
\end{tabular}
\begin{tablenotes}
       	\footnotesize
       	\item[a] The core team from the SEP included: one Director General, one Coordinator of Academic Activities, one Head of Technical Issues and Monitoring, and two Department Chiefs. The core team in each state-level education authority generally included three staff members at the ``Area Subdirector'' level.  The core team that developed the classroom observation tool included five senior staff from the SEP---one ``Area Director,'' one ``Area Subdirector,''  two ``Department Directors,'' and one analyst. The tool was adapted from an existing classroom observation tool developed in 2011 as part of a large-scale study on classroom time use \cite{bruns2014}. The core team that developed the data to guide the instruction tool included eight senior staff from the SEP---one ``Area Director,'' five ``Area Subdirectors,'' and two IT experts. The tool was developed to implement the implementation of the \textit{Escuela al Centro}  strategy and involved close coordination with staff from the Curriculum Area of the SEP.

       	 \end{tablenotes}
\end{threeparttable}
\end{table}

\subsection{Short-term leadership certificate training program}\label{sec:diplomado}
Some of the principals in ``direct training'' schools participated in a short-term leadership certificate training program. The state-level education authorities selected this program based on Federal SEP guidelines related to national school principals' profile standards. These standards define principals as school and community leaders who: (i) know the school's and classroom's dynamics, as well as the school's organization and operation; (ii) are recognized as professionals who continuously participate in professional development activities to improve the quality of the educational service; (iii) assume and promote the legal and ethical principles inherent in their roles and educational work, to ensure students' right to a quality education; and (iv) know the school's social and cultural context and establish collaborative relationships with the community, school area, and other instances, to enrich the educational task.\footnote{The school principals profile standards are available at: \url{http://servicioprofesionaldocente.sep.gob.mx/portal-docente-2014-2018/2018/PPI_PROMOCION_EB_2018_19012018.pdf}}

The DMWS instrument used to measure school principals' managerial capacity is constructed based on four dimensions of managerial practices, including operations management, people management, target setting, and monitoring. When adapting the DMWS instrument to Mexico, the Federal SEP included an additional dimension related to leadership as this aligned well with the national school principal's profile standards. However, the DWMS measure used here is constructed using only the original four dimensions.
\end{document}

%% file: tables/N_TotalEscuelas.tex
1,198

%% file: tables/index_sted3_coef_PEC_PLUS_vs_PEC.tex
.13

%% file: tables/index_sted3_pvalue_PEC_PLUS_vs_PEC.tex
0.018

%% file: tables/prom_pca_std_RuleOut_PEC_PLUS_vs_PEC_robust.tex
0.08

%% file: tables/N_TotalEscuelas_Control.tex
599

%% file: tables/N_TotalEscuelas_Treatment.tex
599

%% file: tables/prom_pca_coef_PEC_PLUS_vs_PEC.tex
0.03

%% file: tables/prom_pca_pvalue_PEC_PLUS_vs_PEC.tex
0.24

%% file: tables/index_sted3_coef_PEC_PLUS_vs_PEC_bloom.tex
.029

%% file: tables/prom_pca_coef_IV_Causal.tex
.065

%% file: tables/f_T_estu_General_mean.tex
279

%% file: tables/f_T_profe_General_mean.tex
9.4

%% file: tables/f_studteach_ratio_General_mean.tex
29

%% file: tables/Urbanas_General_mean.tex
40

%% file: tables/Alta_marginacion_General_mean.tex
38

%% file: tables/N_f_T_estu_General_Control.tex
599

%% file: tables/N_f_T_estu_General_PecPlus.tex
599

%% file: tables/N_f_T_estu_General_Dif2.tex
1,197

%% file: tables/ComplianceStallings.tex
All training sessions (40 hours)&        0.01&        0.24&        0.23\sym{***}\\
                    &      (0.10)&      (0.43)&      (0.02)         \\
Some training sessions (10-40 hours)&        0.39&        0.86&        0.44\sym{***}\\
                    &      (0.49)&      (0.35)&      (0.03)         \\

%% file: tables/N_obs_participo_40_Control.tex
304

%% file: tables/N_obs_participo_40_PecPlus.tex
533

%% file: tables/N_obs_participo_40_Dif2.tex
837

%% file: tables/ComplianceSISAT.tex
All training sessions (40 hours)&        0.01&        0.19&        0.18\sym{***}\\
                    &      (0.09)&      (0.39)&      (0.02)         \\
Some training sessions (10-40 hours)&        0.32&        0.72&        0.39\sym{***}\\
                    &      (0.47)&      (0.45)&      (0.03)         \\

%% file: tables/N_sis_participo_40_Control.tex
402

%% file: tables/N_sis_participo_40_PecPlus.tex
464

%% file: tables/N_sis_participo_40_Dif2.tex
866

%% file: tables/DWMS_2015_1.tex
0.00

%% file: tables/DWMS_2015_3.tex
0.02

%% file: tables/General_PEC_PLUSESTRA.tex
                    &        0.13\sym{**} &        0.14\sym{**} &        0.13\sym{**} &       0.027         &       0.093\sym{*}  &     -0.0091         \\
                    &     (0.053)         &     (0.056)         &     (0.060)         &     (0.052)         &     (0.056)         &     (0.060)         \\
No. of obs.         &         913         &         913         &         913         &         913         &         913         &         911         \\

%% file: tables/Resultados_PEC_PLUSVSPECESTR.tex
                    &       0.031         &       0.027         &       0.035         &       0.035         \\
                    &     (0.029)         &     (0.027)         &     (0.029)         &     (0.029)         \\
No. of obs.         &      39,263         &      39,665         &      37,958         &      37,958         \\

%% file: tables/prom_pca_RuleOut_PEC_PLUS_vs_PEC.tex
0.09

%% file: tables/prom_pca_coef_IV.tex
0.49

%% file: tables/IV_Valora_Management.tex
Attended $>$ 10 hrs of training&        0.36\sym{***}&                     &        0.15\sym{*}  &                     \\
                    &      (0.11)         &                     &     (0.070)         &                     \\
Attended all trainings&                     &        0.69\sym{**} &                     &        0.28\sym{*}  \\
                    &                     &      (0.21)         &                     &      (0.13)         \\
N. of obs.          &         808         &         808         &      28,906         &      28,906         \\
F test (first stage)&         292         &         143         &         240         &         138         \\

%% file: tables/IV_ContextoSurvey.tex
Ever                &         1.1\sym{*}  &                     &         .68\sym{*}  &                     \\
                    &       (.55)         &                     &       (.39)         &                     \\
Past 12 months      &                     &           1\sym{**} &                     &         .56\sym{*}  \\
                    &                     &        (.5)         &                     &       (.31)         \\
N. of obs.          &         850         &         850         &      29,731         &      29,731         \\
F test (first stage)&          16         &          26         &          13         &          30         \\

%% file: tables/Balance_PyNP_allSchools.tex
Students in math achievement L-IV (\%)&        8.08&       10.95&       -2.87\sym{***}\\
                    &     (11.70)&     (17.79)&      (0.36)         \\
Students in math achievement L-I (\%)&       60.07&       54.96&        5.11\sym{***}\\
                    &     (22.01)&     (28.04)&      (0.67)         \\
Students in language achievement L-IV (\%)&        2.99&        4.93&       -1.94\sym{***}\\
                    &      (5.28)&     (10.68)&      (0.17)         \\
Students in language achievement L-I (\%)&       51.83&       47.63&        4.21\sym{***}\\
                    &     (20.38)&     (28.02)&      (0.62)         \\
Marginalization     &        0.58&        0.53&        0.05\sym{***}\\
                    &      (0.49)&      (0.50)&      (0.01)         \\
Urbanization        &        0.40&        0.37&        0.03\sym{**} \\
                    &      (0.49)&      (0.48)&      (0.01)         \\
Number of students  &      279.55&      196.79&       82.75\sym{***}\\
                    &    (163.88)&    (199.19)&      (4.94)         \\
Number of teachers  &        9.45&        6.56&        2.89\sym{***}\\
                    &      (4.31)&      (5.72)&      (0.13)         \\
Student-teacher ratio&       28.63&       29.42&       -0.79\sym{***}\\
                    &      (7.05)&     (11.09)&      (0.22)         \\

%% file: tables/N_T_estu_Participa.tex
1,194

%% file: tables/N_T_estu_NoParticipa.tex
20,611

%% file: tables/N_T_estu_Dif_NPvsP.tex
21,805

%% file: tables/Balance_reescucha.tex
Direct training     &        0.50&        0.52&       -0.02         \\
                    &      (0.50)&      (0.50)&      (0.04)         \\
Students in math achievement L-IV (\%)&        8.00&        8.38&       -0.61         \\
                    &     (11.78)&     (11.45)&      (0.78)         \\
Students in math achievement L-I (\%)&       60.17&       59.73&        0.93         \\
                    &     (21.73)&     (22.98)&      (1.49)         \\
Students in language achievement L-IV (\%)&        2.95&        3.10&       -0.25         \\
                    &      (5.27)&      (5.33)&      (0.37)         \\
Students in language achievement L-I (\%)&       52.04&       51.11&        1.72         \\
                    &     (20.03)&     (21.59)&      (1.43)         \\
Marginalization     &        0.58&        0.55&        0.02         \\
                    &      (0.49)&      (0.50)&      (0.03)         \\
Urbanization        &        0.38&        0.47&       -0.06\sym{*}  \\
                    &      (0.49)&      (0.50)&      (0.03)         \\
Number of students  &      280.56&      276.03&        3.45         \\
                    &    (161.77)&    (171.27)&     (11.03)         \\
Number of teachers  &        9.43&        9.55&        0.08         \\
                    &      (4.27)&      (4.48)&      (0.30)         \\
Student-teacher ratio&       28.90&       27.69&        0.41         \\
                    &      (6.98)&      (7.22)&      (0.43)         \\

%% file: tables/N_T_estu_NoRee.tex
267

%% file: tables/N_T_estu_Ree.tex
927

%% file: tables/N_T_estu_Dif_NRvsR.tex
1,194

%% file: tables/Balance_reescucha_DID.tex
Direct training     &      -0.014         &                     &      -0.045         \\
                    &     (0.024)         &                     &      (0.11)         \\
Students in math achievement L-IV (\%)&                     &    -0.00076         &     0.00011         \\
                    &                     &    (0.0012)         &    (0.0016)         \\
Students in language achievement L-IV (\%)&                     &    -0.00052         &      0.0022         \\
                    &                     &    (0.0028)         &    (0.0047)         \\
Marginalization     &                     &     -0.0040         &       0.018         \\
                    &                     &     (0.031)         &     (0.043)         \\
Urbanization        &                     &      -0.073\sym{**} &       -0.11\sym{**} \\
                    &                     &     (0.033)         &     (0.045)         \\
Student-teacher ratio&                     &      0.0031         &      0.0022         \\
                    &                     &    (0.0021)         &    (0.0029)         \\
Direct training $\times$ Students in math achievement L-IV (\%)&                     &                     &     -0.0017         \\
                    &                     &                     &    (0.0023)         \\
Direct training $\times$ Students in language achievement L-IV (\%)&                     &                     &     -0.0030         \\
                    &                     &                     &    (0.0059)         \\
Direct training $\times$ Marginalization&                     &                     &      -0.044         \\
                    &                     &                     &     (0.055)         \\
Direct training $\times$ Urbanization&                     &                     &       0.064         \\
                    &                     &                     &     (0.059)         \\
Direct training $\times$ Student-teacher ratio&                     &                     &      0.0017         \\
                    &                     &                     &    (0.0037)         \\
No. of obs.         &       1,194         &       1,193         &       1,193         \\

%% file: tables/N_Cursos_General_Control.tex
565

%% file: tables/N_Cursos_General_PecPlus.tex
545

%% file: tables/N_Cursos_General_Dif2.tex
1,110

%% file: tables/DWMS_2015_Detailed.tex
Operations          &      -0.020         &                     &                     &                     \\
                    &     (0.025)         &                     &                     &                     \\
Monitoring          &                     &      0.0061         &                     &                     \\
                    &                     &     (0.024)         &                     &                     \\
Targets             &                     &                     &     0.00039         &                     \\
                    &                     &                     &     (0.026)         &                     \\
People              &                     &                     &                     &     -0.0087         \\
                    &                     &                     &                     &     (0.028)         \\
No. of obs.         &      20,049         &      20,049         &      20,049         &      20,049         \\

%% file: tables/Resultados_PEC_PLUSVSPECESTR_robust.tex
                    &       0.035         &       0.032         &       0.032         &       0.035         \\
                    &     (0.029)         &     (0.025)         &     (0.025)         &     (0.024)         \\
No. of obs.         &      37,958         &      37,958         &      37,958         &      37,958         \\

%% file: tables/Resultados_IV.tex
                    &        0.39         &        0.45         &        0.49         &        0.49         \\
                    &      (0.30)         &      (0.31)         &      (0.34)         &      (0.34)         \\
No. of obs.         &      30,956         &      31,270         &      29,926         &      29,926         \\

%% file: tables/Resultados_eficiencia_1.tex
            &      0.0308         &      0.0251         &       13.65         \\
            &     (0.253)         &     (0.114)         &     (8.734)         \\
No. of obs. &       1,186         &       1,185         &       1,192         \\
Control mean&       99.22         &        0.72         &      258.49         \\

%% file: tables/Balance_Obseracion.tex
Direct training     &        0.64&        0.17&        0.51\sym{***}\\
                    &      (0.48)&      (0.38)&      (0.03)         \\
Students in math achievement L-IV (\%)&        8.41&        7.30&        1.85\sym{**} \\
                    &     (12.14)&     (10.56)&      (0.80)         \\
Students in math achievement L-I (\%)&       60.07&       60.06&       -1.58         \\
                    &     (21.98)&     (22.10)&      (1.45)         \\
Students in language achievement L-IV (\%)&        3.12&        2.68&        0.75\sym{**} \\
                    &      (5.69)&      (4.13)&      (0.36)         \\
Students in language achievement L-I (\%)&       51.34&       53.03&       -3.32\sym{**} \\
                    &     (19.95)&     (21.37)&      (1.36)         \\
Marginalization     &        0.59&        0.56&        0.01         \\
                    &      (0.49)&      (0.50)&      (0.03)         \\
Urbanization        &        0.40&        0.42&       -0.02         \\
                    &      (0.49)&      (0.49)&      (0.03)         \\
Number of students  &      282.89&      271.45&       17.25\sym{*}  \\
                    &    (164.83)&    (161.50)&      (9.82)         \\
Number of teachers  &        9.58&        9.14&        0.45\sym{*}  \\
                    &      (4.35)&      (4.20)&      (0.26)         \\
Student-teacher ratio&       28.60&       28.71&        0.50         \\
                    &      (7.13)&      (6.87)&      (0.39)         \\

%% file: tables/N_T_estu_Obs.tex
845

%% file: tables/N_T_estu_NoObs.tex
349

%% file: tables/N_T_estu_Dif_NOvsO.tex
1,194

%% file: tables/Balance_Obseracion_DID.tex
Direct training     &        0.39\sym{***}&                     &        0.12         \\
                    &     (0.023)         &                     &      (0.11)         \\
Students in math achievement L-IV (\%)&                     &      0.0019         &      0.0015         \\
                    &                     &    (0.0014)         &    (0.0019)         \\
Students in language achievement L-IV (\%)&                     &      0.0032         &     -0.0038         \\
                    &                     &    (0.0025)         &    (0.0055)         \\
Marginalization     &                     &       0.012         &       0.029         \\
                    &                     &     (0.032)         &     (0.046)         \\
Urbanization        &                     &      -0.026         &      -0.017         \\
                    &                     &     (0.032)         &     (0.048)         \\
Student-teacher ratio&                     &      0.0030         &     -0.0030         \\
                    &                     &    (0.0021)         &    (0.0029)         \\
Direct training $\times$ Students in math achievement L-IV (\%)&                     &                     &      0.0017         \\
                    &                     &                     &    (0.0025)         \\
Direct training $\times$ Students in language achievement L-IV (\%)&                     &                     &      0.0054         \\
                    &                     &                     &    (0.0059)         \\
Direct training $\times$ Marginalization&                     &                     &      -0.026         \\
                    &                     &                     &     (0.052)         \\
Direct training $\times$ Urbanization&                     &                     &       0.028         \\
                    &                     &                     &     (0.055)         \\
Direct training $\times$ Student-teacher ratio&                     &                     &      0.0084\sym{**} \\
                    &                     &                     &    (0.0034)         \\
No. of obs.         &       1,194         &       1,193         &       1,193         \\

%% file: tables/Balance_Herramientas.tex
Direct training     &        0.53&        0.41&        0.13\sym{***}\\
                    &      (0.50)&      (0.49)&      (0.03)         \\
Students in math achievement L-IV (\%)&        8.30&        7.46&       -0.35         \\
                    &     (11.67)&     (11.81)&      (0.85)         \\
Students in math achievement L-I (\%)&       59.35&       62.17&       -0.39         \\
                    &     (22.04)&     (21.83)&      (1.51)         \\
Students in language achievement L-IV (\%)&        3.08&        2.73&        0.17         \\
                    &      (5.66)&      (3.96)&      (0.28)         \\
Students in language achievement L-I (\%)&       51.54&       52.70&       -0.03         \\
                    &     (20.40)&     (20.33)&      (1.38)         \\
Marginalization     &        0.62&        0.46&        0.05\sym{*}  \\
                    &      (0.49)&      (0.50)&      (0.03)         \\
Urbanization        &        0.38&        0.48&        0.02         \\
                    &      (0.49)&      (0.50)&      (0.03)         \\
Number of students  &      281.89&      272.72&       15.97         \\
                    &    (165.34)&    (159.63)&     (10.28)         \\
Number of teachers  &        9.54&        9.21&        0.37         \\
                    &      (4.36)&      (4.15)&      (0.27)         \\
Student-teacher ratio&       28.60&       28.74&        0.63         \\
                    &      (7.08)&      (6.98)&      (0.40)         \\

%% file: tables/N_T_estu_Herr.tex
889

%% file: tables/N_T_estu_NoHerr.tex
305

%% file: tables/N_T_estu_Dif_NHvsH.tex
1,194

%% file: tables/Balance_Herramientas_DID.tex
Direct training     &       0.089\sym{***}&                     &        0.16         \\
                    &     (0.024)         &                     &      (0.11)         \\
Students in math achievement L-IV (\%)&                     &    -0.00092         &     -0.0022         \\
                    &                     &    (0.0014)         &    (0.0020)         \\
Students in language achievement L-IV (\%)&                     &      0.0024         &      0.0019         \\
                    &                     &    (0.0023)         &    (0.0058)         \\
Marginalization     &                     &       0.061\sym{**} &        0.12\sym{***}\\
                    &                     &     (0.031)         &     (0.045)         \\
Urbanization        &                     &       0.023         &       0.084\sym{*}  \\
                    &                     &     (0.033)         &     (0.048)         \\
Student-teacher ratio&                     &      0.0029         &      0.0023         \\
                    &                     &    (0.0020)         &    (0.0030)         \\
Direct training $\times$ Students in math achievement L-IV (\%)&                     &                     &      0.0027         \\
                    &                     &                     &    (0.0026)         \\
Direct training $\times$ Students in language achievement L-IV (\%)&                     &                     &    -0.00091         \\
                    &                     &                     &    (0.0062)         \\
Direct training $\times$ Marginalization&                     &                     &       -0.11\sym{**} \\
                    &                     &                     &     (0.055)         \\
Direct training $\times$ Urbanization&                     &                     &       -0.10\sym{*}  \\
                    &                     &                     &     (0.058)         \\
Direct training $\times$ Student-teacher ratio&                     &                     &     0.00070         \\
                    &                     &                     &    (0.0036)         \\
No. of obs.         &       1,194         &       1,193         &       1,193         \\

%% file: tables/DWMS_het_1_1.tex
                    &       0.095         &       0.091         &        0.18\sym{***}&        0.22\sym{***}\\
                    &     (0.071)         &     (0.069)         &     (0.065)         &     (0.075)         \\

%% file: tables/DWMS_het_1_2.tex
                    &       0.070         &       0.080         &      -0.012         &       -0.16         \\
                    &     (0.071)         &      (0.11)         &    (0.0087)         &      (0.11)         \\

%% file: tables/DWMS_het_1_3.tex
                    &        0.20\sym{***}&       0.024         &      0.0095         &       0.016         \\
                    &     (0.053)         &     (0.081)         &    (0.0065)         &     (0.086)         \\
No. of obs.         &         511         &         913         &         913         &         913         \\
Control mean        &        0.12         &       -0.05         &       -0.05         &       -0.05         \\

%% file: tables/PLANEA_het_1_1.tex
                    &       0.033         &       0.046         &      0.0076         &       0.010         &       0.047         \\
                    &     (0.030)         &     (0.042)         &     (0.037)         &     (0.037)         &     (0.044)         \\

%% file: tables/PLANEA_het_1_2.tex
                    &      0.0063         &      -0.052         &       0.056         &      0.0043         &      -0.027         \\
                    &     (0.025)         &     (0.042)         &     (0.059)         &    (0.0051)         &     (0.057)         \\

%% file: tables/PLANEA_het_1_3.tex
                    &        0.22\sym{***}&       0.037         &       0.070\sym{*}  &    -0.00023         &       -0.21\sym{***}\\
                    &     (0.018)         &     (0.026)         &     (0.041)         &    (0.0034)         &     (0.043)         \\
No. of obs.         &      37,958         &      19,112         &      37,958         &      37,867         &      37,958         \\
Control mean        &       -0.02         &        0.00         &       -0.02         &       -0.02         &       -0.02         \\

%% file: tables/Cambio_PEC_PLUSESTRA.tex
                    &      -0.030         \\
                    &     (0.031)         \\
No. of obs.         &       1,010         \\
Indirect training mean&         .43         \\

%% file: tables/CambioDWMS_het_1_1.tex
                    &        0.16\sym{**} \\
                    &     (0.073)         \\

%% file: tables/CambioDWMS_het_1_2.tex
                    &      -0.087         \\
                    &      (0.10)         \\

%% file: tables/CambioDWMS_het_1_3.tex
                    &       0.025         \\
                    &     (0.073)         \\
No. of obs.         &         909         \\
Control mean        &       -0.05         \\

%% file: tables/CambioPLANEA_het_1_1.tex
                    &       0.042         \\
                    &     (0.039)         \\

%% file: tables/CambioPLANEA_het_1_2.tex
                    &      -0.027         \\
                    &     (0.059)         \\

%% file: tables/CambioPLANEA_het_1_3.tex
                    &      -0.063         \\
                    &     (0.042)         \\
No. of obs.         &      37,465         \\
Control mean        &       -0.01         \\

%% file: tables/valora_1a.tex
Implementation index Stallings&       0.049\sym{*}  &                     &                     &                     \\
            &     (0.029)         &                     &                     &                     \\
Use index Stallings&                     &       0.064\sym{**} &                     &                     \\
            &                     &     (0.028)         &                     &                     \\
Implementation index SisAT&                     &                     &       0.064\sym{**} &                     \\
            &                     &                     &     (0.027)         &                     \\
Use index SisAT&                     &                     &                     &       0.086\sym{***}\\
            &                     &                     &                     &     (0.033)         \\
No. of obs. &         650         &         645         &         691         &         686         \\

%% file: tables/valora_2a.tex
Implementation index Stallings&       0.024         &                     &                     &                     &       0.017         &                     &                     &                     &       0.024         &                     &                     &                     \\
            &     (0.016)         &                     &                     &                     &     (0.016)         &                     &                     &                     &     (0.016)         &                     &                     &                     \\
Use index Stallings&                     &      0.0087         &                     &                     &                     &       0.027         &                     &                     &                     &       0.020         &                     &                     \\
            &                     &     (0.018)         &                     &                     &                     &     (0.017)         &                     &                     &                     &     (0.019)         &                     &                     \\
Implementation index SisAT&                     &                     &      0.0044         &                     &                     &                     &       0.014         &                     &                     &                     &      0.0098         &                     \\
            &                     &                     &     (0.015)         &                     &                     &                     &     (0.015)         &                     &                     &                     &     (0.016)         &                     \\
Use index SisAT&                     &                     &                     &     -0.0084         &                     &                     &                     &      -0.022         &                     &                     &                     &      -0.016         \\
            &                     &                     &                     &     (0.017)         &                     &                     &                     &     (0.017)         &                     &                     &                     &     (0.017)         \\
No. of obs. &      27,643         &      27,516         &      28,994         &      28,711         &      27,966         &      27,837         &      29,247         &      28,965         &      26,682         &      26,561         &      28,076         &      27,807         \\

%% file: tables/Valora_1.tex
                    &        0.39\sym{***}&        0.38\sym{***}&        0.15\sym{**} &      -0.082         \\
                    &     (0.074)         &     (0.071)         &     (0.067)         &     (0.068)         \\
No. of obs.         &         827         &         822         &         866         &         860         \\
Control mean        &       -0.27         &       -0.23         &       -0.08         &        0.05         \\